\documentclass[letterpaper,onecolumn]{IEEEtran}
\usepackage[T1]{fontenc}
\usepackage{amsmath,amsfonts,amssymb,mathtools,bm,booktabs}
\usepackage{array}
\usepackage{textcomp}
\usepackage{stfloats}
\usepackage{url}
\usepackage{graphicx}
\usepackage{cite}
\usepackage[hidelinks,bookmarksnumbered]{hyperref}
\usepackage{bookmark}
\allowdisplaybreaks[2]
\newtheorem{theorem}{Theorem}
\newtheorem{lemma}{Lemma}
\newtheorem{proposition}{Proposition}
\hypersetup{pdftitle={A Projection Criterion for Gaussian Phase Transitions in Basis Pursuit},pdfauthor={Zirui Chen, Yongsheng Zhang, Yifei Ji, Zhen Dong, and Weijian Liu}}

\begin{document}
\title{A Projection Criterion for Gaussian Phase~Transitions in Basis Pursuit}
\author{Zirui~Chen, Yongsheng~Zhang, Yifei~Ji,
  Zhen~Dong, and Weijian~Liu
  \thanks{Z. Chen, Y. Zhang, Y. Ji, and Z. Dong are with the College of Electronic Science and Technology, National University of Defense Technology, Changsha 410073, China (e-mail: chenzirui0115@163.com, zyscn2024@163.com, jyfnudt@163.com, and dongzhen@nudt.edu.cn).}%
  \thanks{W. Liu is with the Wuhan Electronic Information Institute, Wuhan 430019, China (e-mail: liuvjian@163.com).}}
\maketitle

\begin{abstract}
We prove that basis pursuit (BP) has the Gaussian phase transition for any full-row-rank $M\times N$ sensing matrix whose centered row-space projection has maximum column $\ell_4$ norm $O(N^{-1/4})$. Let $M/N\to d$ and $k/N\to p$, with $d,p\in(0,1)$. For a uniformly random support of size $k$ and independent uniform signs or phases, BP recovers the signal exactly if $d>\Delta_\beta(p)$ and fails to recover it if $d<\Delta_\beta(p)$. Both conclusions hold with probability tending to one, simultaneously for all positive amplitudes. Here, $\Delta_\beta(p)$ is the Gaussian threshold for the measurement ratio ($\beta=1$ over $\mathbb R$, $\beta=2$ over $\mathbb C$). Examples include equiangular tight frames, fixed unions of mutually unbiased bases, and uniformly subsampled bounded orthogonal or unitary transforms. We also construct a single ordering of the Fourier rows that gives the Gaussian threshold at every limiting measurement ratio in $(0,1)$. The $\ell_4$ norm bound yields a Gaussian limit for a finite iteration and controls its error uniformly over feasible directions.
\end{abstract}


\section{Introduction}\label{sec:intro}
Which half of the Fourier coefficients of a sparse signal should we measure? For a signal of even length $N$, retaining only the even frequencies of the normalized discrete Fourier transform (DFT) makes columns $j$ and $j+N/2$ identical for $0\le j<N/2$. Thus, even a signal with a single nonzero entry cannot be recovered uniquely.

Now suppose the signal has a uniformly random support of size $k$ and independent uniform phases. Instead of taking the even frequencies, we select $N/2$ frequencies uniformly at random without replacement. The asymptotic threshold for $k/N$ in basis pursuit (BP) is about $22.9\%$, the same as for complex Gaussian measurements. What property of the selected rows accounts for this difference? We give a projection criterion and use it to construct a fixed set of $N/2$ Fourier rows that attains the Gaussian threshold.

Consider a signal $\bm x\in\mathbb F^N$ measured through $\bm y=\bm A\bm x$, where $\mathbb F=\mathbb R$ or $\mathbb C$ and $\bm A\in\mathbb F^{M\times N}$. BP~\cite{cds,foucart} solves
\begin{equation}\label{eq:bp}
 \min_{\bm z\in\mathbb{F}^N}\|\bm z\|_1\quad\text{s.t.}\ \bm A\bm z=\bm y,
\end{equation}
where $\|\bm z\|_1=\sum_{i=0}^{N-1}|z_i|$. If $\bm x$ is the unique solution of~\eqref{eq:bp}, we say that BP recovers $\bm x$ exactly. The feasible set is $\bm x+\ker\bm A$, where $\ker\bm A$ is the null space of $\bm A$. Thus, two matrices with the same row space give the same recovery problem.

Suppose $k/N\to p$ and $M/N\to d$ as $N\to\infty$. For fixed $p$, a phase transition occurs if there is a threshold for $d$, above which BP succeeds and below which BP fails, in each case with probability tending to one. For Gaussian measurements, one can compute this threshold by minimizing a function of one variable. We prove that the same threshold applies to any fixed sensing matrix satisfying our projection criterion. The criterion depends on how the orthogonal projection onto the row space distributes the energy of each coordinate vector.

\subsection{Main Contributions}
\subsubsection{The projection criterion}
We center the row-space projection of a full-row-rank matrix by subtracting $(M/N)\bm I_N$. If each column of the resulting matrix has $\ell_4$ norm at most $(C/N)^{1/4}$ for a fixed $C$, BP has the Gaussian phase transition over both $\mathbb R$ and $\mathbb C$. The result holds for a uniformly random support and independent uniform signs or phases, simultaneously for all positive amplitudes.

\subsubsection{A deterministic Fourier ordering}
For Fourier measurements, checking the $\ell_4$ norm bound reduces to counting differences between selected frequencies. Then, we construct a single ordering of the rows for each $N$. Every prefix satisfies this bound, so the same ordering works at every limiting measurement ratio in $(0,1)$.

\subsubsection{A proof of both sides of the transition}
A finite projection iteration gives a descent direction below the threshold and an approximate certificate above it. The same $\ell_4$ norm bound that determines the Gaussian limit of the iteration also lets us control the certificate error over the entire null space. This uniform control turns a mean-square approximation into exact recovery.

\subsection{Related Work}
\subsubsection{Gaussian thresholds and structured measurements}
For real Gaussian measurements, Donoho and Tanner~\cite{dtcountfaces,dtundersampling} located the BP phase transition through the neighborliness of randomly projected cross-polytopes. Amelunxen et al.~\cite{almt} related the critical number of measurements to the statistical dimension of the descent cone. The same curve arises from approximate message passing (AMP)~\cite{dmm} and minimax denoising~\cite{djm}. For complex signals, the modulus couples the real and imaginary parts of each entry. Maleki et al.~\cite{camp} predicted the corresponding complex Gaussian threshold.

For structured measurements, Donoho and Tanner~\cite{dtobserved} observed numerically that several measurement ensembles share a common phase transition curve. Monajemi et al.~\cite{monajemi2013} found close agreement with Gaussian measurements even for deterministic matrices. Experiments with partial Fourier measurements~\cite{yang} point to the same phenomenon in the complex case.

\subsubsection{From worst-case to typical supports}
Coherence measures how closely two distinct normalized columns can align. For unions of bases, classical recovery guarantees rely on coherence and uncertainty principles~\cite{dh,eb,gn} or bounds on the spark~\cite{shen,zg}. Such guarantees must cover every support of a given size. For example, the identity--Fourier pair $[\bm I_n\ \bm F_n]$ has the smallest possible coherence among pairs of orthonormal bases, yet the classical coherence bound guarantees recovery only at sparsity of order $\sqrt n$. With a uniformly random support and independent uniform phases, however, the same pair has the Gaussian threshold at sparsity proportional to $n$ (Section~\ref{sec:frames}).

Cand\`es and Romberg~\cite{cr} studied random supports with random signs or phases. Other approaches use the conditioning of random subdictionaries~\cite{sines,tropp} or statistical restricted isometry~\cite{barg}. Extensions address nonuniform support sampling~\cite{rs}, pairs of general dictionaries~\cite{kdb}, and sparse corruptions~\cite{stud,pope}.

When the sensing matrix is a union of bases, recovering the coefficients amounts to separating components that are sparse in different bases. For convex demixing under random relative orientations, McCoy and Tropp derived sharp bounds for two or more components~\cite{mt,many}. Using the replica method, Kabashima et al.~\cite{kab} predicted the real Gaussian BP threshold for independent Haar orthogonal bases with equal sparsity ratios. Vehkaper{\"a} et al.~\cite{veh} and Wen et al.~\cite{wen} studied regularized least squares for structured orthogonal ensembles.

\subsubsection{Universality of the Gaussian phase transition}
Bayati et al.~\cite{blm} proved universality for polytope phase transitions and AMP. Later work treated AMP with semirandom matrices~\cite{dls}, compared AMP iterates via tensor networks~\cite{wzf}, and analyzed polynomial first-order methods on certain deterministic matrices~\cite{gjkp}. Oymak and Tropp~\cite{ot} proved sharp recovery thresholds for random linear maps. The threshold results in~\cite{blm,ot} assume independent entries, whereas the comparisons in~\cite{dls,wzf,gjkp} concern a fixed number of iterations under structural assumptions on the matrix. In contrast, our criterion can be checked for any deterministic or random sensing matrix using only its row-space projection.

Dudeja et al.~\cite{dsl} studied spectral universality in regularized regression with nearly deterministic designs. Haikin et al.~\cite{hzg} observed multivariate analysis of variance (MANOVA) spectra in random subframes. In fact, matching spectra or the statistics of finitely many iterates does not by itself prove exact BP recovery. A vanishing mean-square error can hide a violation of a single dual constraint. In this paper, we show that above the Gaussian threshold, our projection criterion controls the effect of this error on all normalized feasible directions. Below it, we construct a feasible direction that strictly decreases the $\ell_1$ norm.

\subsubsection{Fourier measurements}
Cand\`es et al.~\cite{crt} proved recovery of a fixed sparse signal from random Fourier samples. Rudelson and Vershynin~\cite{rvfourier} gave a uniform guarantee for all signals of a given sparsity. Cand\`es and Fernandez-Granda~\cite{cfg} proved recovery of separated spikes from low frequencies. For unitary matrices with entries bounded by $B/\sqrt N$, Chen et al.~\cite{chen} sampled the rows and support independently and uniformly. Then, for $k\le cM$, BP recovers all signals on the chosen support simultaneously with high probability, where $c>0$ depends only on $B$ and the measurement ratio. These sufficient conditions are often conservative and do not identify the exact threshold separating BP recovery from failure.

\subsection{Organization}
Section~\ref{sec:main} states the main theorem. Section~\ref{sec:examples} gives applications and limitations. Section~\ref{sec:strategy} outlines the proof. Sections~\ref{sec:approx}--\ref{sec:finish} derive the threshold, control the approximation error uniformly, and prove Theorem~\ref{th:main}. Section~\ref{sec:end} concludes.

\subsection{Notation}
Bold letters denote vectors and matrices. For $\mathcal S\subseteq\mathcal I_N=\{0,\ldots,N-1\}$, we write $\mathcal S^c$ for its complement, $|\mathcal S|$ for its size, and $\bm v_{\mathcal S}$ for the restriction of $\bm v$ to $\mathcal S$. We use $\mathbf 1_E$ for the indicator of an event $E$ and $\bm e_j$ for the $j$th coordinate vector. An overline denotes complex conjugation, and $\bm A^*$ is the conjugate transpose of $\bm A$. We use $\langle\bm u,\bm v\rangle=\bm u^*\bm v$ and its real part for convexity and differentiation. The symbols $\operatorname{ran}$ and $\operatorname{tr}$ denote range and trace, respectively. We write $\bm A_{:j}$ and $\bm A_{i:}$ for column $j$ and row $i$ of $\bm A$. For $1\le b<\infty$, let $\|\bm v\|_{[b]}=N^{-1/b}\|\bm v\|_b$. In particular, $\|\bm v\|_{[2]}$ is the root mean square.

We use $\mathbb P$, $\mathbb E$, and $\operatorname{Var}$ for probability, expectation, and variance. Subscripts specify the source of randomness. We write $X_N\xrightarrow{\mathbb P}X$ for convergence in probability and $o_{\mathbb P}(1)$ for convergence to zero in probability. An event holds with high probability if its probability tends to one as $N\to\infty$. The positive constants $c,C$ may change from line to line.

\section{Main Result}\label{sec:main}
The row space determines which signals produce the same data, and our projection criterion depends only on this space. We present the criterion, state the main theorem, and explain why the $\ell_4$ norm bound has the optimal order.
\subsection{Projection Criterion and Threshold}
Let $\bm A$ have full row rank $M$ and assume $d_N=M/N\to d\in(0,1)$. We define the orthogonal projections onto the row space and the null space of $\bm A$ as
\begin{equation}\label{eq:proj}
 \bm H=\bm A^*(\bm A\bm A^*)^{-1}\bm A,\quad \bm Q=\bm I_N-\bm H,
\end{equation}
respectively, and write $\bm T=\bm H-d_N\bm I_N$ for the centered row-space projection. The projection criterion is the following $\ell_4$ norm bound on the columns of $\bm T$:
\begin{equation}\label{eq:criterion}
 \max_{0\le j<N}\|\bm T\bm e_j\|_4\le (C/N)^{1/4},
\end{equation}
where $C$ is a constant independent of $N$.

We draw $\mathcal{S}$ uniformly from the $k$-subsets of $\mathcal{I}_N$ and sample $\bm s=(s_i)_{i=0}^{N-1}$ with independent entries uniform on $\mathbb S_{\mathbb F}=\{z\in\mathbb F:|z|=1\}$, the set of signs $\{-1,1\}$ over $\mathbb R$ or the unit circle over $\mathbb C$. The support $\mathcal S$ and the vector $\bm s$ are independent. The signal has entries
\begin{equation}\label{eq:model}
 x_i=b_i s_i\mathbf{1}_{\{i\in\mathcal{S}\}},
\end{equation}
where $b_i>0$ are arbitrary amplitudes and $k/N\to p\in(0,1)$. We write $\beta=\dim_{\mathbb{R}}\mathbb{F}$, so $\beta=1$ over $\mathbb{R}$ and $\beta=2$ over $\mathbb{C}$. A standard Gaussian $Z$ over $\mathbb{F}$ has $\beta$ independent real components with distribution $\mathcal N(0,1/\beta)$, so $\mathbb{E}|Z|^2=1$.
For a given sparsity ratio $p$, we define the threshold for the measurement ratio by
\begin{equation}\label{eq:Delta}
 \Delta_\beta(p)=\min_{a\ge0}\left\{p(1+a^2)+(1-p)\mathbb{E}(|Z|-a)_+^2\right\},
\end{equation}
where $t_+=\max(t,0)$. The two terms in~\eqref{eq:Delta} correspond to active and inactive coordinates. At an active coordinate of sign or phase $s_i$, the mean squared distance from $Z$ to $as_i$ is $1+a^2$. At an inactive coordinate, the squared distance to the ball of radius $a$ is $(|Z|-a)_+^2$. The threshold is the minimum average cost over all radii $a\ge0$.

\subsection{Main Theorem}

\begin{theorem}[A projection criterion for the Gaussian phase transition]\phantomsection\label{th:main}
Let $\bm A$ be a full-row-rank sensing matrix over $\mathbb{F}$ with $M/N\to d\in(0,1)$. Suppose that the centered row-space projection $\bm T$ satisfies the $\ell_4$ norm bound~\eqref{eq:criterion} with a constant independent of $N$. Draw $\bm x$ according to~\eqref{eq:model} with $k/N\to p\in(0,1)$. Then the threshold for the measurement ratio $d$ is $\Delta_\beta(p)$ in~\eqref{eq:Delta}. With high probability, the following conclusions hold simultaneously for all positive amplitudes:
\begin{enumerate}
\item Recovery: If $d>\Delta_\beta(p)$, BP recovers $\bm x$ exactly. More precisely, for a constant $c>0$ independent of $N$ and the amplitudes,
\begin{equation}\label{eq:growth}
 \|\bm x+\bm h\|_1-\|\bm x\|_1\ge c\|\bm h\|_1\quad(\bm h\in\ker\bm A).
\end{equation}
\item Failure: If $d<\Delta_\beta(p)$, BP fails to recover $\bm x$ because some feasible $\bm z$ satisfies $\|\bm z\|_1<\|\bm x\|_1$.
\end{enumerate}
\end{theorem}

The proof of Theorem~\ref{th:main} is given in Sections~\ref{sec:approx}--\ref{sec:finish}.

\begin{figure}[!t]
\centering
\ifCLASSOPTIONtwocolumn
\includegraphics[width=\columnwidth]{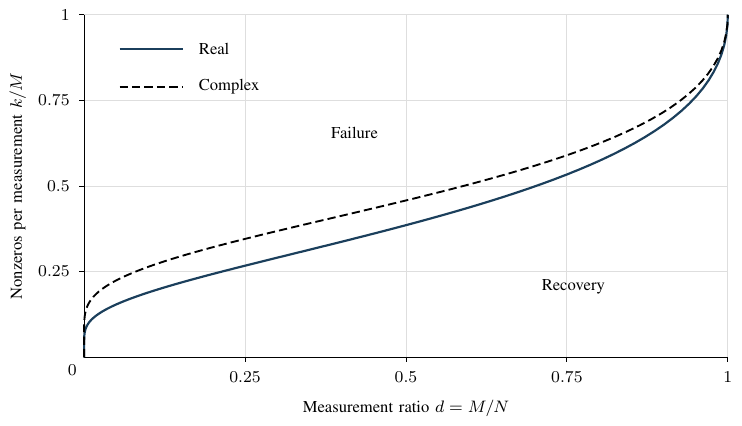}
\else
\includegraphics{fig1.pdf}
\fi
\caption{The phase transition curve $d=\Delta_\beta(p)$ in the $(M/N,k/M)$ plane. At fixed $d$, points below the curve satisfy $d>\Delta_\beta(p)$ (recovery), and points above it satisfy $d<\Delta_\beta(p)$ (failure).}\label{fig:curve}
\end{figure}

Under~\eqref{eq:criterion}, randomizing only the support and signs or phases gives the Gaussian BP threshold even for a deterministic matrix. To interpret the result at a fixed measurement ratio $d$, let the sparsity threshold $p_\beta(d)$ solve $\Delta_\beta(p)=d$. For the half-sampling example in the \hyperref[sec:intro]{Introduction}, $p_2(1/2)\approx0.228946$. Since $k/M\to p/d$, this is the point $k/M\approx0.457893$ on the complex curve in Fig.~\ref{fig:curve}. Table~\ref{tab:threshold} reports both ratios, and Appendix~\ref{app:gauss} gives the computation.

\subsection{The Scale of the \texorpdfstring{$\ell_4$}{l4} Norm Bound}
For the centered row-space projection $\bm T$, we define the maximum column $\ell_4$ norm by
\begin{equation}\label{eq:columns}
 L_4(\bm T)=\max_j\left(\sum_i|T_{ij}|^4\right)^{1/4}.
\end{equation}
Thus,~\eqref{eq:criterion} is equivalent to $L_4(\bm T)\le(C/N)^{1/4}$. To see why this scale is natural, we apply $\bm T$ to a coordinate vector $\bm e_j$ and use $\bm H^2=\bm H$ to obtain
\begin{equation}\label{eq:colenergy}
 \|\bm T\bm e_j\|_2^2
    =d_N^2+(1-2d_N)H_{jj}.
\end{equation}
Since $0\le H_{jj}\le1$, the squared column norm in~\eqref{eq:colenergy} lies between $d_N^2$ and $(1-d_N)^2$ and is bounded away from zero. The Cauchy--Schwarz inequality gives
$\|\bm T\bm e_j\|_4^4\ge N^{-1}\|\bm T\bm e_j\|_2^4$.
Thus the order $N^{-1/4}$ in~\eqref{eq:criterion} is optimal for every column. More explicitly, for any set $S$ of $m$ coordinates, we have
\[
 \sum_{i\in S}|T_{ij}|^2\le\sqrt{m}\,\|\bm T\bm e_j\|_4^2\le\sqrt{Cm/N},
\]
which means that no set of $o(N)$ coordinates can carry a fixed fraction of a column's energy.

\begin{table}[!t]
\centering
\caption{Points on the Phase Transition Curve $d=\Delta_\beta(p)$}\label{tab:threshold}
\setlength{\tabcolsep}{5pt}
\begin{tabular}{ccccc}\toprule
 &\multicolumn{2}{c}{Real}&\multicolumn{2}{c}{Complex}\\\cmidrule(lr){2-3}\cmidrule(lr){4-5}
 $d=M/N$ & $k/N$ & $k/M$ & $k/N$ & $k/M$\\\midrule
0.10 & 0.018943 & 0.189429 & 0.026434 & 0.264340\\
0.25 & 0.066846 & 0.267384 & 0.086408 & 0.345633\\
0.37 & 0.119614 & 0.323282 & 0.147949 & 0.399863\\
0.50 & 0.192845 & 0.385690 & 0.228946 & 0.457893\\
0.60 & 0.263034 & 0.438391 & 0.303317 & 0.505528\\
0.75 & 0.400284 & 0.533712 & 0.442372 & 0.589830\\
0.90 & 0.610352 & 0.678169 & 0.644226 & 0.715807\\
\bottomrule
\end{tabular}
\end{table}

Averaging~\eqref{eq:colenergy} over $j$ gives $N^{-1}\|\bm T\|_{\rm F}^2=d_N(1-d_N)$, where $\|\cdot\|_{\rm F}$ denotes the Frobenius norm. Invertible row operations, column permutations, and multiplication of columns by unit scalars preserve $L_4(\bm T)$. Replacing the row space by its orthogonal complement changes $\bm T$ to $-\bm T$ and also preserves $L_4(\bm T)$.

\section{Applications to Sensing Matrices}\label{sec:examples}
Theorem~\ref{th:main} reduces the study of BP phase transitions to a property of the row-space projection. We now examine how this property can be achieved in different sensing designs. We first construct a deterministic ordering of Fourier rows. Then, we identify classes of frames and unions of bases that satisfy the criterion directly. Finally, we show that uniform row sampling provides another way to meet it. Two examples clarify the scope of the criterion. Table~\ref{tab:examples} lists the matrix classes and the corresponding propositions.

\begin{table*}[!t]
\centering\small
\setlength{\extrarowheight}{1.8pt}
\caption{Examples of Sensing Matrices Covered by Theorem~\ref{th:main}}\label{tab:examples}
\setlength{\tabcolsep}{4pt}
\begin{tabular*}{\linewidth}{@{\extracolsep{\fill}}>{\raggedright\arraybackslash}p{.27\linewidth}>{\raggedright\arraybackslash}p{.58\linewidth}c@{}}
\toprule
\textbf{Class} & \textbf{Examples of sensing matrices} & \textbf{Proposition}\\
\midrule
Deterministic row selections & Fourier and Walsh matrices with greedily selected rows & \ref{pr:order}\\
Equiangular tight frames & Harmonic frames from difference sets, Hadamard frames, and Steiner frames & \ref{pr:frames}\\
Unions of orthonormal bases & Identity--Fourier and identity--Hadamard pairs; fixed unions of mutually unbiased bases & \ref{pr:frames}\\
\midrule
Uniformly subsampled transforms & Fourier, Hadamard, discrete cosine, and discrete sine matrices & \ref{pr:rows}\\
Haar row spaces & Fixed rows of Haar orthogonal or unitary matrices; standard Gaussian matrices & \ref{pr:haar}\\
Unions of masked bases & Fourier bases with independent uniform row phases or Hadamard bases with independent uniform row signs & \ref{pr:masks}\\
Random mixing & Random unitary convolution and its Walsh analogue at fixed output locations & \ref{pr:mix}\\
\midrule
Independent entries & Rademacher and uniform-phase matrices & \ref{pr:iid}\\
\bottomrule
\end{tabular*}
\end{table*}

\subsection{Deterministic Fourier Measurements}\label{sec:fourier}
For even $N$, selecting the even frequencies gives $H_{0,N/2}=1/2$ because columns $0$ and $N/2$ coincide and each has squared norm $1/2$. This one entry already violates~\eqref{eq:criterion}. To find a better choice, we use Fourier analysis on finite abelian groups to reduce the projection criterion to counting differences between selected frequencies.

Let $G$ be a finite abelian group of order $N$. Its characters are maps $\chi_\xi:G\to\mathbb{S}_{\mathbb{C}}$ satisfying $\chi_\xi(x+y)=\chi_\xi(x)\chi_\xi(y)$. The characters form the dual group under pointwise multiplication, so $\chi_{\xi-\eta}(x)=\chi_\xi(x)\overline{\chi_\eta(x)}$. We select a set $R$ of $M$ rows from the normalized character table. This includes multidimensional DFTs and, on a binary vector space, the real Walsh transform. Write
\[
 S_R(x)=\sum_{\xi\in R}\chi_\xi(x),\quad c_R(t)=|R\cap(R+t)|.
\]
Here $R+t=\{\xi+t:\xi\in R\}$, so $c_R(t)$ counts ordered pairs in $R$ with difference $t$. For row $\xi$ and column $x$, the table entry is $N^{-1/2}\chi_\xi(x)$. Consequently, $H_{xy}=S_R(y-x)/N$. Centering removes precisely the value at $y=x$. To compute $L_4(\bm T)$, we first expand the square to obtain
\[
 |S_R(x)|^2=\sum_{\xi,\eta\in R}\chi_{\xi-\eta}(x)
           =\sum_t c_R(t)\chi_t(x).
\]
Parseval gives $\sum_x|S_R(x)|^4=N\sum_t c_R(t)^2$. We subtract the term $|S_R(0)|^4=M^4$ and use $\sum_t c_R(t)=M^2$ to obtain
\begin{equation}\label{eq:energy}
 L_4(\bm T)^4=\frac{1}{N^4}\sum_{x\ne0}|S_R(x)|^4
 =\frac1{N^3}\sum_t\left(c_R(t)-\frac{M^2}N\right)^2 .
\end{equation}

Thus~\eqref{eq:criterion} is equivalent to $\sum_t c_R(t)^2=M^4/N+O(N^2)$. A difference set satisfies~\eqref{eq:criterion} because the counts are constant away from zero.

For the cyclic DFT, taking the first $M$ rows in their natural order gives $R=\{0,\ldots,M-1\}$. A geometric sum yields
\[
 |H_{0,1}|=\frac{|S_R(1)|}{N}
 =\frac{\sin(\pi M/N)}{N\sin(\pi/N)}
 \longrightarrow\frac{\sin(\pi d)}{\pi}.
\]
Since $T_{0,1}=H_{0,1}$, the nonzero limit of $|T_{0,1}|$ rules out~\eqref{eq:criterion} for $0<d<1$. Instead, we choose a new ordering of all $N$ frequencies before taking the first $M$ rows.

\begin{proposition}[One ordering for all measurement ratios]\phantomsection\label{pr:order}
For every such character table, there is a deterministic ordering $\xi_0,\ldots,\xi_{N-1}$ of the rows such that every prefix $R_M=\{\xi_0,\ldots,\xi_{M-1}\}$ satisfies $L_4(\bm T)^4\le N^{-1}+N^{-2}$.
\end{proposition}
\begin{IEEEproof}
Start with $R_0=\varnothing$. After $j$ choices, choose the next frequency $\xi_j$ to minimize the following score over all unused frequencies $\xi$:
\begin{equation}\label{eq:greedy}
 \sum_{x\ne0}(|S_{R_j}(x)|^2+1)\operatorname{Re}\big(\overline{S_{R_j}(x)}\chi_\xi(x)\big).
\end{equation}
Break ties in a fixed order and set $R_{j+1}=R_j\cup\{\xi_j\}$. For $|z|=1$, the score comes from the expansion
\[
\ifCLASSOPTIONtwocolumn
\begin{aligned}
 |s+z|^4&=(|s|^2+1)^2+4(|s|^2+1)\operatorname{Re}(\bar s z)\\
 &\quad+4[\operatorname{Re}(\bar s z)]^2.
\end{aligned}
\else
 |s+z|^4=(|s|^2+1)^2+4(|s|^2+1)\operatorname{Re}(\bar s z)+4[\operatorname{Re}(\bar s z)]^2.
\fi
\]
Using $[\operatorname{Re}(\bar s z)]^2\le |s|^2$ leaves just one term that depends on the choice of row:
\[
 |s+z|^4\le |s|^4+6|s|^2+1+4(|s|^2+1)\operatorname{Re}(\bar s z).
\]
For $x\ne0$, the sum of the unused characters at $x$ equals $-S_{R_j}(x)$. Thus the average score among unused rows is
\[
 -\frac1{N-j}\sum_{x\ne0}(|S_{R_j}(x)|^2+1)|S_{R_j}(x)|^2\le0.
\]
The cross terms sum to four times the minimum score in~\eqref{eq:greedy}, so their sum is nonpositive. Writing $E_j=\sum_{x\ne0}|S_{R_j}(x)|^4$ and using $\sum_{x\ne0}|S_{R_j}(x)|^2=j(N-j)$ gives
\[
 E_{j+1}\le E_j+6j(N-j)+N-1 .
\]
The increments on the right are nonnegative and sum to at most $N^3+N^2$ over $0\le j<N$. Starting with $E_0=0$ gives the same bound at every prefix. Divide by $N^4$ in~\eqref{eq:energy}.
\end{IEEEproof}

A single Fourier row ordering gives the Gaussian BP threshold at every limiting measurement ratio $d\in(0,1)$. For the cyclic DFT with even $N$, the first $N/2$ rows in this ordering give the sparsity threshold $k/N\approx0.229$ stated in the \hyperref[sec:intro]{Introduction}. One Fourier transform evaluates all scores in~\eqref{eq:greedy} at each step. Appendix~\ref{app:realorder} adapts the construction to real Fourier measurements in every dimension.

\subsection{Tight Frames and Unions of Bases}\label{sec:frames}
For a unit-norm tight frame with columns $\bm a_j$, the row-space projection is $\bm H=d_N\bm A^*\bm A$. The diagonal of $\bm T$ vanishes, so~\eqref{eq:criterion} becomes
\begin{equation}\label{eq:frame}
 \max_j\sum_{i\ne j}|\langle \bm a_i, \bm a_j\rangle|^4=O(N^{-1}).
\end{equation}
The corresponding sum of squares is $\|\bm A^*\bm a_j\|_2^2-1=d_N^{-1}-1$. With $\mu$ denoting the coherence, the left side of~\eqref{eq:frame} is at most $\mu^2(d_N^{-1}-1)$. Thus $\mu=O(N^{-1/2})$ suffices.
\begin{proposition}[Tight frames and unions of bases]\phantomsection\label{pr:frames}
A unit-norm equiangular tight frame has $L_4(\bm T)^4=d_N^2(1-d_N)^2/(N-1)$. For fixed $L\ge2$, a union of $L$ mutually unbiased bases has $L_4(\bm T)^4=(L-1)/(L^3N)$. Both satisfy~\eqref{eq:criterion}.
\end{proposition}
\begin{IEEEproof}
For an equiangular tight frame, $|\langle\bm a_i,\bm a_j\rangle|^2=(d_N^{-1}-1)/(N-1)$ for all $i\ne j$. Since $T_{ij}=d_N\langle\bm a_i,\bm a_j\rangle$ off the diagonal, the sum in~\eqref{eq:columns} equals $(N-1)d_N^4[(d_N^{-1}-1)/(N-1)]^2$ for every column.

For a union $\bm A=[\bm U_0\ \cdots\ \bm U_{L-1}]$ of $L\ge2$ orthonormal bases in dimension $n$, with $L$ fixed, we have $N=Ln$ and $d_N=1/L$. For column $j$ of block $b$, the sum in~\eqref{eq:frame} is
\[
 \sum_{a\ne b}\|(\bm U_a^*\bm U_b)\bm e_j\|_4^4 .
\]
Since the summands are nonnegative and $L$ is fixed, the $\ell_4$ norm bound is equivalent to $L_4(\bm U_a^*\bm U_b)=O(n^{-1/4})$ for every ordered pair $a\ne b$. In particular, $\|\bm U_a^*\bm U_b\|_{\max}\le B/\sqrt n$ suffices, where $\|\cdot\|_{\max}$ denotes the largest entry modulus.

For mutually unbiased bases, the inner products across bases all have modulus $1/\sqrt n$~\cite{mub}. Each column of $\bm T$ thus has $(L-1)n$ nonzero entries of modulus $1/(L\sqrt n)$, so $L_4(\bm T)^4=(L-1)n/(L\sqrt n)^4=(L-1)/(L^3N)$.
\end{IEEEproof}

Both families attain the Gaussian BP threshold without randomizing the matrix. Examples of equiangular tight frames include harmonic frames from difference sets, Hadamard frames~\cite{etf}, and Steiner frames~\cite{steiner} in the proportional regime. The identity--Fourier and identity--Hadamard pairs both give $L_4(\bm T)^4=1/(8N)$. Their sparsity thresholds are in the $d=1/2$ row of Table~\ref{tab:threshold}, in the appropriate field. For real bases with equal sparsity ratios, the threshold agrees with the prediction in~\cite{kab} for random orthogonal blocks. Appendix~\ref{app:bases} verifies~\eqref{eq:criterion} for quadratically modulated Fourier bases in arbitrary dimensions and constructs real mutually unbiased bases in dimensions $4^m$.

\subsection{Uniformly Subsampled Transforms}\label{sec:subsample}
The row set in Section~\ref{sec:fourier} was chosen by design. If we choose the rows uniformly without replacement, we can dispense with the group structure altogether.
\begin{proposition}[Uniform sampling without replacement]\phantomsection\label{pr:rows}
Suppose $\bm U$ is orthogonal or unitary and $L_4(\bm U)^4\le C/N$. A uniform sample of $M$ rows satisfies~\eqref{eq:criterion} with high probability.
\end{proposition}
\begin{IEEEproof}
We use Talagrand's concentration inequality for independent real or complex coordinates bounded in modulus by $b$~\cite[Th.~9]{tao}. For a convex function $g$ with Lipschitz constant $\operatorname{Lip}(g)=\sup_{x\ne y}\|g(x)-g(y)\|_2/\|x-y\|_2$ in real Euclidean coordinates,
\begin{equation}\label{eq:tal}
 \mathbb{P}\{|g-\mathbb{E} g|>t\}\le C\exp[-ct^2/(b\operatorname{Lip}(g))^2].
\end{equation}
The real and imaginary parts of each coordinate may be dependent.

First, take independent Bernoulli$(d_N)$ indicators $\varepsilon_i$. Let $\bm 1$ be the all-ones vector and $\operatorname{diag}(\bm v)$ the diagonal matrix with diagonal $\bm v$. Column $j$ of $\bm U^*\operatorname{diag}(\bm\varepsilon-d_N\bm 1)\bm U$ is $\bm B_j(\bm\varepsilon-d_N\bm 1)$, where $\bm B_j=\bm U^*\operatorname{diag}(\bm U_{:j})$. By the Cauchy--Schwarz inequality,
\[
 \|(\bm B_j)_{i:}\|_2^2=\sum_l|U_{li}|^2|U_{lj}|^2\le C/N .
\]
In the fourth moment expansion, each surviving term has either two pairs of indices or one index repeated four times. Thus the fourth moment of entry $i$ is at most $C\|(\bm B_j)_{i:}\|_2^4\le C/N^2$. Summing over $i$ and taking the fourth root bounds the expected $\ell_4$ norm by $CN^{-1/4}$.

For $1\le r\le\infty$, write $\|\bm B\|_{2\to r}=\sup_{\|\bm v\|_2=1}\|\bm B\bm v\|_r$ for the induced operator norm, with $\|\bm v\|_\infty=\max_i|v_i|$. The Lipschitz constant of $\bm v\mapsto\|\bm B_j\bm v\|_4$ is $\|\bm B_j\|_{2\to4}$. Unitarity and $\max_i|U_{ij}|\le L_4(\bm U)$ give the first bound below, and the preceding row estimate gives the second:
\[
 \|\bm B_j\|_{2\to2}\le C N^{-1/4},\quad
 \|\bm B_j\|_{2\to\infty}\le C N^{-1/2}.
\]
Since $\|\bm v\|_4^2\le\|\bm v\|_2\|\bm v\|_\infty$, we obtain
\[
 \|\bm B_j\|_{2\to4}\le C N^{-3/8}.
\]
Applying~\eqref{eq:tal} with a Lipschitz bound of $CN^{-3/8}$ and a deviation of $N^{-1/4}$ gives a tail bound of $C\exp(-cN^{1/4})$ per column.

Finally, conditional on $\sum_i\varepsilon_i=M$, the row set is uniform of the required size and the matrix we have bounded is precisely $\bm T$. Stirling's inequalities give $\mathbb{P}\{\sum_i\varepsilon_i=M\}\ge c/\sqrt N$. Thus the chance that any column violates the bound after conditioning is at most $CN^{3/2}\exp(-cN^{1/4})$. The constants in this estimate are uniform over $1\le M<N$.
\end{IEEEproof}

Thus, uniform row sampling gives the Gaussian BP threshold for Fourier, Hadamard, and orthonormal cosine and sine transforms. Indeed, for $\|\bm U\|_{\max}\le B/\sqrt N$, each column has $\ell_4$ norm at most $(B^2/N)^{1/4}$ since its squared Euclidean norm is one.

For this and the other random designs in Table~\ref{tab:examples}, assume the matrix is independent of the signal. If~\eqref{eq:criterion} holds with high probability for a common $C$, we can condition on the matrix. Indeed, the error probability in Theorem~\ref{th:main} tends to zero uniformly over matrices satisfying~\eqref{eq:criterion}. Otherwise, we could select a deterministic sequence along which the error stays bounded away from zero. The proof in Section~\ref{sec:both} gives a common constant in~\eqref{eq:growth}. Averaging over the matrix gives the same threshold.

\subsection{Scope and Limitations}\label{sec:limits}
The $\ell_4$ norm bound also holds with high probability for Haar row spaces, standard Gaussian matrices, and fixed unions of independent Haar bases (Proposition~\ref{pr:haar}, Appendix~\ref{app:haar}). It also holds for fixed unions of independently masked bounded bases (Proposition~\ref{pr:masks}, Appendix~\ref{app:masks}). Random mixing gives the same threshold for unitary convolution sampled at any fixed output locations (Proposition~\ref{pr:mix}, Appendix~\ref{app:mix}). For independent, centered, unit-variance entries, uniform integrability of the eighth powers suffices. This includes Rademacher and uniform-phase matrices (Proposition~\ref{pr:iid}, Appendix~\ref{app:iid}).

The next two examples show why the $\ell_4$ norm bound is not necessary and why low coherence alone is not sufficient.

\subsubsection{Different block sizes}
Consider the direct sum $[\bm I_n\ \bm F_n]\oplus[\bm I_m\ \bm F_m]$ with $m=\lceil\log n\rceil$, where $\lceil\cdot\rceil$ denotes the ceiling. Both blocks have measurement ratio $1/2$. In the smaller block, each column of $\bm T$ has $\ell_4$ norm $(16m)^{-1/4}$, much larger than $N^{-1/4}$ for $N=2(n+m)$. Yet BP separates into two problems, each satisfying~\eqref{eq:criterion} in its own dimension. By the hypergeometric variance bound, both sparsity ratios converge in probability to $p$. Conditional on the counts, the supports are uniform within their blocks. Choose a shrinking neighborhood of $p$ that contains both ratios with high probability. Theorem~\ref{th:main} applies uniformly over the corresponding counts by the subsequence argument in Section~\ref{sec:subsample}. Thus the direct sum has the Gaussian threshold even though~\eqref{eq:criterion} fails.

\subsubsection{Low coherence alone}
In contrast, let $\bm W_n$ be a normalized real Hadamard matrix and consider the direct sum $\bm I_{rn}\oplus 2^{-1/2}[\bm I_n\ \bm W_n]$. The rows are orthonormal and the coherence after column normalization is $1/\sqrt n$. Fix $1/2<p<1$. Then, choose an integer $r$ large enough that $(r+1)/(r+2)>\Delta_1(p)$. With high probability, the second block has more than $n$ active columns. They are dependent, so a nonzero real null vector is supported on the active set. Along this direction the objective is locally affine, so BP fails to recover the signal. Here a positive fraction of the coordinates are fully observed at the expense of the others. Thus BP can fail on the predicted recovery side despite low coherence.

\section{Proof Strategy}\label{sec:strategy}
A single feasible descent direction proves BP failure. By contrast, recovery requires the objective to increase along every nonzero feasible direction. These two tasks lead to the null-space and row-space projections in~\eqref{eq:proj}, respectively.

\subsection{Descent Directions and Recovery Certificates}
For the moment, use independent Bernoulli$(p)$ support indicators. We return to a prescribed support size at the end of Section~\ref{sec:finish}. The only directions in which we can move without changing the data are the vectors in $\ker\bm A$. For any $\bm h\in\mathbb F^N$, the directional derivative is
\begin{equation}\label{eq:slope}
 D_{\mathcal{S}}(\bm h)=\left.\frac{\mathrm d}{\mathrm dt}\|\bm x+t\bm h\|_1\right|_{t=0^+}
 =\operatorname{Re}\langle \bm s_{\mathcal{S}}, \bm h_{\mathcal{S}}\rangle+\|\bm h_{\mathcal{S}^c}\|_1 .
\end{equation}
Indeed, at a nonzero entry the derivative of $|b_i s_i+t h_i|$ is $\operatorname{Re}(\bar s_i h_i)$, whereas at zero the right derivative is $|h_i|$. This explains why the amplitudes $b_i$ disappear. Convexity bounds the increment at $t=1$ from below by the right derivative at zero.

\subsubsection{One direction for failure}
For failure, it suffices to find one vector in $\operatorname{ran}\bm Q$ with negative directional derivative. If $\bm v$ already has a negative directional derivative of order $N$, we can tolerate a small mean-square error in moving it to $\operatorname{ran}\bm Q$, since
\begin{equation}\label{eq:lipslope}
 N^{-1}|D_{\mathcal{S}}(\bm v)-D_{\mathcal{S}}(\bm h)|\le N^{-1}\|\bm v-\bm h\|_1\le\lVert \bm v-\bm h\rVert_{[2]}.
\end{equation}
Thus, if $D_{\mathcal{S}}(\bm v)/N\le-\epsilon$ for some fixed $\epsilon>0$, any null vector $\bm h$ with $\|\bm v-\bm h\|_{[2]}<\epsilon$ shows that BP fails to recover the signal.

\subsubsection{All directions for recovery}
We normalize the directions by their $\ell_1$ norm and write
\[
 \mathcal{K}=\{\bm h\in\ker\bm A:\|\bm h\|_1\le1\}.
\]
For exact recovery, we seek a vector in the row space equal to $\bm s$ on $\mathcal{S}$ and bounded in modulus by $r<1$ elsewhere. For $0<r\le1$ and a vector $\bm\xi$ of prescribed values on $\mathcal{S}$, define the constraint set
\begin{equation}\label{eq:box}
 \mathcal{B}_{\mathcal{S}}(\bm \xi,r)=
 \{\bm w:\bm w_{\mathcal{S}}=\bm \xi_{\mathcal{S}},\ \|\bm w_{\mathcal{S}^c}\|_\infty\le r\}.
\end{equation}
For any $\bm w\in\mathcal{B}_{\mathcal{S}}(\bm s,r)$, the squared distance to the row space is
\begin{equation}\label{eq:consensus}
 \min_{\bm v\in\mathbb{F}^M}\|\bm w-\bm A^*\bm v\|_2^2=\|\bm Q\bm w\|_2^2 .
\end{equation}
For $\bm h\in\ker\bm A$, we have $\langle \bm w, \bm h\rangle=\langle \bm Q\bm w, \bm h\rangle$. Splitting the inner product over $\mathcal{S}$ and $\mathcal{S}^c$, we bound $|\langle\bm w_{\mathcal S^c},\bm h_{\mathcal S^c}\rangle|$ by $r\|\bm h_{\mathcal{S}^c}\|_1$. Hence,
\begin{equation}\label{eq:basic}
 \begin{aligned}
 |\langle \bm s_{\mathcal{S}}, \bm h_{\mathcal{S}}\rangle|&\le r\|\bm h_{\mathcal{S}^c}\|_1+|\langle \bm Q\bm w, \bm h\rangle|,\\
 D_{\mathcal{S}}(\bm h)&\ge(1-r)\|\bm h_{\mathcal{S}^c}\|_1
 -\|\bm h\|_1\sup_{\bm u\in\mathcal{K}}|\langle \bm Q\bm w, \bm u\rangle|.
 \end{aligned}
\end{equation}
The lower bound in~\eqref{eq:basic} guides the proof. We must control the error uniformly over null vectors and show that $(1-r)\|\bm h_{\mathcal S^c}\|_1$ absorbs the error. Indeed, even a row-space vector satisfying the constraints with $r<1$ would give no positive lower bound here on a null vector supported entirely on $\mathcal{S}$.

\subsection{A Common Threshold for Both Projections}\label{sec:split}
Set the matrix aside for a moment and consider one standard Gaussian variable $Z$. At a nonzero coordinate with sign or phase $s$, the subdifferential of $z\mapsto |z|$ is $\{s\}$, whereas at zero it is the closed unit ball. Scale these sets by $a>0$ and project $Z$ onto the appropriate set. The resulting clipped part equals $as$ on the support and the projection of $Z$ onto the ball of radius $a$ off the support.

Dividing the clipped part by $a$ gives exactly the coordinate constraints in~\eqref{eq:box} with $r=1$. On the support, the remainder $Z-as$ contributes $-a$ on average to the directional derivative in~\eqref{eq:slope}. Off the support, its modulus is $(|Z|-a)_+$. Its mean squared modulus, averaged over both types of coordinates, is precisely the expression minimized in~\eqref{eq:Delta}.

\begin{figure}[!t]
\centering
\includegraphics{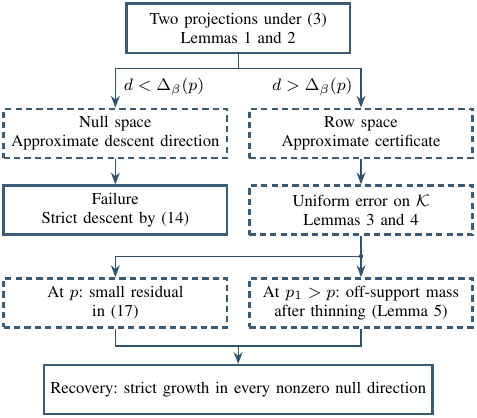}
\caption{Proof of Theorem~\ref{th:main} for independent support indicators. The recovery argument uses the same estimate at two support inclusion probabilities.}\label{fig:flow}
\end{figure}

At the minimizing scale, the two parts are orthogonal in mean square. Then, we compare their energies with the codimension fractions of the two target spaces. For failure, the remainder has energy $\Delta_\beta(p)$ and the null space has limiting codimension fraction $d$. For recovery, the clipped part has energy $1-\Delta_\beta(p)$ and the row space has limiting codimension fraction $1-d$. Whenever the energy exceeds the corresponding fraction, Lemma~\ref{le:sides} adjusts the scale so that Lemma~\ref{le:match} can fit that part to the target space. The two comparisons give $d<\Delta_\beta(p)$ and $d>\Delta_\beta(p)$, respectively. Fig.~\ref{fig:flow} shows how each approximation leads to a conclusion about BP.

Both constructions use the same $\ell_4$ norm bound. For either target projection $\bm P\in\{\bm H,\bm Q\}$, write $e_N=\operatorname{rank}(\bm P)/N$. Then
\begin{equation}\label{eq:flat}
 \bm P-e_N\bm I_N=
 \begin{cases}
  \bm T,&\bm P=\bm H,\\
  -\bm T,&\bm P=\bm Q.
 \end{cases}
\end{equation}
In particular, corresponding columns of the two centered projections have the same $\ell_4$ norm.

\subsection{From Mean-Square Error to Strict Growth}\label{sec:strict}
On the failure side, a small mean-square error preserves a strictly negative normalized directional derivative by~\eqref{eq:lipslope}. On the recovery side, the two terms in~\eqref{eq:basic} must be controlled simultaneously for every null vector.

\subsubsection{Make the error uniform}
Lemmas~\ref{le:match} and~\ref{le:sides} give an approximate certificate with a fixed margin $1-r>0$ off the support. Among the admissible residuals $\bm Q\bm w$, we choose the one of smallest Euclidean norm. This choice varies nonexpansively with the prescribed values, so smoothing the signs or phases gives control in each fixed direction. Lemma~\ref{le:head} uses the columns of $\bm T$ to extend this control to all of $\mathcal K$. Lemma~\ref{le:uniform} applies the estimate and removes the smoothing. For a fixed $0<\rho<1$ and every $\bm h\in\ker\bm A$, the result is
\begin{equation}\label{eq:aim}
 |\langle \bm s_{\mathcal S},\bm h_{\mathcal S}\rangle|
 \le \rho\|\bm h_{\mathcal S^c}\|_1+\varepsilon_N\|\bm h\|_1,
\end{equation}
where the same nonnegative error $\varepsilon_N=o_{\mathbb P}(1)$ works for all $\bm h$.

\subsubsection{Make the margin uniform}
The margin $1-\rho$ helps only if a fixed fraction of each null vector lies outside $\mathcal S$. Lemma~\ref{le:gap} constructs $\mathcal S$ by randomly thinning a Bernoulli$(p_1)$ support with $p_1>p$ and $d>\Delta_\beta(p_1)$. Applying~\eqref{eq:aim} at $p_1$ controls even directions chosen after thinning. For some $\tau>0$, with high probability,
\[
 \|\bm h_{\mathcal S^c}\|_1\ge \tau\|\bm h\|_1\quad(\bm h\in\ker\bm A).
\]
Combining the off-support mass bound with~\eqref{eq:slope} and~\eqref{eq:aim} gives the bound we seek:
\[
 D_{\mathcal S}(\bm h)\ge
 \big[(1-\rho)\tau-\varepsilon_N\big]\|\bm h\|_1.
\]
The coefficient $(1-\rho)\tau-\varepsilon_N$ exceeds $(1-\rho)\tau/2$ with high probability. Then, convexity gives the strict growth in~\eqref{eq:growth}.

\section{From Projection Approximation to the Gaussian Threshold}\label{sec:approx}
How can a vector have prescribed limiting coordinate statistics and still lie close to a fixed subspace? Lemma~\ref{le:match} answers this question for both spaces in Table~\ref{tab:targets}. Lemma~\ref{le:sides} applies the approximation to the two parts of a Gaussian variable and shows why both lead to the same threshold.
\begin{table}[!t]
\centering
\caption{Two Uses of Lemma~\ref{le:match}}\label{tab:targets}
\setlength{\tabcolsep}{4pt}
\renewcommand{\arraystretch}{1.12}
\begin{tabular}{@{}lcc@{}}
\toprule
 & Failure & Recovery\\
\midrule
Target space & $\ker\bm A$ & $\operatorname{ran}\bm A^*$\\
Projection $\bm P$ & $\bm Q$ & $\bm H$\\
Dimension fraction $e$ & $1-d$ & $d$\\
Codimension fraction $q$ & $d$ & $1-d$\\
Part of the Gaussian & Remainder & Clipped part\\
Energy at the minimum & $\Delta_\beta(p)$ & $1-\Delta_\beta(p)$\\
Lemma~\ref{le:sides} yields & Strict descent & Small residual\\
\bottomrule
\end{tabular}
\end{table}

\subsection{The Role of the Iteration}
Why not generate the coordinates independently and project the resulting vector? For either projection $\bm P$ in~\eqref{eq:flat}, let $e=\lim e_N$, $q_N=1-e_N$ and $q=1-e$. For independent centered entries $v_i$ of common finite variance, the expected squared projection error per coordinate is
\[
 \mathbb E\|(\bm I_N-\bm P)\bm v\|_{[2]}^2
 =q_N\mathbb E|v_0|^2,
\]
since $\operatorname{tr}(\bm I_N-\bm P)=Nq_N$. Thus direct projection loses a fraction $q_N$ of the expected energy. Instead, we use $\bm P$ itself to generate dependent inputs while preserving the desired limiting coordinate averages.

At each coordinate, a mark $Y=(I,\xi)$ records the activity indicator $I\sim\operatorname{Bernoulli}(p)$ and the value $\xi$ prescribed when $I=1$. We take $\xi$ independent of $I$. For the signal model, $\xi$ is a uniform sign or phase. For smoothing in Section~\ref{sec:uniform}, we allow a random modulus. We assume that $\xi$ is bounded, $\mathbb E|\xi|^2=1$, and $\omega\xi$ has the same law as $\xi$ for every $\omega\in\mathbb S_{\mathbb F}$. We call such a law of $Y$ admissible. For independent copies $Y_i=(I_i,\xi_i)$, set $\bm Y=(Y_i)_{i=0}^{N-1}$, $\bm\xi=(\xi_i)_{i=0}^{N-1}$ and $\mathcal S=\{i:I_i=1\}$.

Let $Z$ be a standard Gaussian independent of $Y$. The target is specified by a scalar function $V(Y,z)=V(I,\xi,z)$ applied coordinatewise. Both parts of the Gaussian split in Section~\ref{sec:split} rotate along with the inputs. Therefore, we require $V$ to be equivariant, i.e.,
\[
 V(I,\omega\xi,\omega z)=\omega V(I,\xi,z)
 \quad(\omega\in\mathbb S_{\mathbb F}).
\]
For an invariant test function, the same input rotation leaves the output unchanged. For instance, $|V|^2$ is invariant. To measure how sensitive $V$ is to its Gaussian input, we use
\begin{equation}\label{eq:jac}
 J_V=\beta^{-1}\mathbb{E}\|\nabla_z V(Y,Z)\|_{\rm F}^2 ,
\end{equation}
where $\nabla_z V$ is the $\beta\times\beta$ real Jacobian of $V$ with respect to the real coordinates of $z$, holding $Y$ fixed.

When $M=N/2$, either projection gives $e_N=q_N=1/2$. Starting with $\bm u^0\in\mathbb F^N$, set $\bm z^j=(2\bm P-\bm I_N)\bm u^j$ and $\bm u^{j+1}=V(\bm Y,\bm z^j)-\bm z^j$. Then
\[
 V(\bm Y,\bm z^j)-2\bm P\bm u^{j+1}=\bm z^j-\bm z^{j+1}.
\]
When successive iterates are close, the target $V(\bm Y,\bm z^j)$ is therefore close to a vector in $\operatorname{ran}\bm P$.

Write $V=V(Y,Z)$. We want $\sqrt{q/e}\,(V-Z)$ to be orthogonal to $Z$ and have unit energy. Orthogonality requires $\mathbb E[\bar ZV]=1$. Then, unit energy requires $\mathbb E|V-Z|^2=e/q$, so $\mathbb E|V|^2=1+e/q=1/q$. For a target $V_0$ with $\mathbb E[\bar ZV_0]\ne0$, setting $V=V_0/\mathbb E[\bar ZV_0]$ reduces these two moment conditions to
\[
 \frac{|\mathbb E[\bar ZV_0]|^2}{\mathbb E|V_0|^2}=q .
\]
We will choose $V_0$ so that the ratio equals $q=d$ for failure or $q=1-d$ for recovery. The bound $J_V<1/q$ ensures that the limiting mean-square difference between successive iterates decays.

\begin{lemma}[Projection approximation]\phantomsection\label{le:match}
Assume~\eqref{eq:criterion}. Take $(\bm P,e)=(\bm H,d)$ or $(\bm Q,1-d)$. Let $V$ be equivariant and, for each $I$, jointly Lipschitz in $(\xi,z)$. Suppose that
\begin{equation}\label{eq:norm}
 \mathbb{E}\bar ZV(Y,Z)=1,\quad \mathbb{E}|V(Y,Z)|^2=1/q,\quad J_V<1/q .
\end{equation}
We define the centered and normalized projection and the update by
\begin{equation}\label{eq:W}
\ifCLASSOPTIONtwocolumn
\begin{aligned}
 \bm W&=(\bm P-e_N\bm I_N)/\sqrt{e_Nq_N},\\
 f(Y,z)&=\sqrt{q/e}\,[V(Y,z)-z].
\end{aligned}
\else
 \bm W=(\bm P-e_N\bm I_N)/\sqrt{e_Nq_N},\quad f(Y,z)=\sqrt{q/e}\,[V(Y,z)-z].
\fi
\end{equation}
We require the update to depend on more than the mark alone, i.e., $\mathbb E|f(Y,Z)-\mathbb E[f(Y,Z)\mid Y]|^2>0$. Draw $\bm u^0$ with independent standard Gaussian entries, independently of $\bm Y$. For $j=0,1,\ldots$, set
\begin{equation}\label{eq:it}
 \bm z^j=\bm W\bm u^j,\quad \bm u^{j+1}=f(\bm Y,\bm z^j).
\end{equation}
The iteration has two properties. First, for every fixed $j$ and continuous invariant test $\psi(Y,z)$ of at most quadratic growth,
\begin{equation}\label{eq:emp}
 N^{-1}\sum_i\psi(Y_i,z_i^j)\xrightarrow{\mathbb{P}}\mathbb{E}\psi(Y,Z).
\end{equation}
Second, for every $\eta>0$, there is a fixed $t$, independent of $N$, such that with high probability
\begin{equation}\label{eq:match}
 \lVert V(\bm Y,\bm z^t)-\bm P\bm u^{t+1}/\sqrt{e_Nq_N}\rVert_{[2]}<\eta .
\end{equation}
\end{lemma}

Thus, for either space in Table~\ref{tab:targets}, the iteration approximates the target while preserving the Gaussian limits in~\eqref{eq:emp}. For each tolerance, we fix the number of steps before letting $N$ tend to infinity. The proof is in Appendix~\ref{app:se}. For general measurement ratios, combining~\eqref{eq:W} and~\eqref{eq:it} gives
\begin{equation}\label{eq:diff}
 V(\bm Y,\bm z^t)-\frac{\bm P\bm u^{t+1}}{\sqrt{e_Nq_N}}
 =\bm z^t-\bm z^{t+1}
   +\left(\sqrt{\frac e q}-\sqrt{\frac{e_N}{q_N}}\right)\bm u^{t+1}.
\end{equation}
Indeed, the update gives $V(\bm Y,\bm z^t)=\bm z^t+\sqrt{e/q}\,\bm u^{t+1}$, while the definition of $\bm W$ gives $\bm P/\sqrt{e_Nq_N}=\bm W+\sqrt{e_N/q_N}\,\bm I_N$. The coefficient of $\bm u^{t+1}$ in~\eqref{eq:diff} tends to zero. For fixed $t$,~\eqref{eq:emp} applied to $|f|^2$ gives $\lVert \bm u^{t+1}\rVert_{[2]}^2\xrightarrow{\mathbb{P}}\mathbb{E}|f(Y,Z)|^2=1$.

\subsection{Splitting the Gaussian Variable}
We write $H_j(a)=\mathbb{E}(|Z|-a)_+^j$ for $j=1,2$ and $M_p(a)=p(1+a^2)+(1-p)H_2(a)$. Differentiation gives
\begin{equation}\label{eq:stat}
\ifCLASSOPTIONtwocolumn
\begin{aligned}
 M_p'(a)&=2[pa-(1-p)H_1(a)],\\
 M_p''(a)&=2[p+(1-p)\mathbb{P}(|Z|>a)]>0 .
\end{aligned}
\else
 M_p'(a)=2[pa-(1-p)H_1(a)],\quad M_p''(a)=2[p+(1-p)\mathbb{P}(|Z|>a)]>0 .
\fi
\end{equation}
Since $M_p'(0)<0$ and $M_p'(a)\to\infty$, the unique minimizer $a_p$ of $M_p$ is positive and varies continuously with $p$. Evaluating the objectives for $p<p'$ at $a_{p'}$ shows strict increase of $\Delta_\beta$, since $1+a^2>H_2(a)$ for $a>0$. As $p\downarrow0$, first fix $a$ large enough to make $H_2(a)$ small and then let $p$ decrease. As $p\uparrow1$, use $p<\Delta_\beta(p)<1$. This proves the existence and uniqueness of $p_\beta(d)$.

The minimization defining $\Delta_\beta$ will now serve a second purpose. It gives a starting point from which to construct a function satisfying~\eqref{eq:norm} on either side of the threshold.
For $a\ge0$, let $\operatorname{clip}_a$ be the Euclidean projection onto $\{w\in\mathbb F:|w|\le a\}$. Explicitly,
\[
 \operatorname{clip}_a(z)=
 \begin{cases}
 z,& |z|\le a,\\
 az/|z|,& |z|>a.
 \end{cases}
\]
The subscript $a$ is the clipping radius. When $a>0$, the sign or phase of each nonzero input is preserved. For $a>0$ and $0<r\le1$, define
\begin{equation}\label{eq:CT}
 C_{a,r}=(a/r)I\xi+(1-I)\operatorname{clip}_a(Z),\quad T_a=Z-C_{a,1}.
\end{equation}
In~\eqref{eq:CT}, $C_{a,1}$ and $T_a$ are the clipped part and the remainder in Table~\ref{tab:targets}, respectively. The factor $1/r$ on the support allows a strict margin. Indeed, $(r/a)C_{a,r}$ equals $\xi$ when $I=1$ and has modulus at most $r$ when $I=0$, as required in~\eqref{eq:box}. On the support, $T_a=Z-a\xi$, while off the support $|T_a|=(|Z|-a)_+$. For each component, we compute its correlation with $Z$ and its energy. The two rows below correspond to failure and recovery, respectively.
\begin{equation}\label{eq:DB}
\begin{alignedat}{2}
 L(a)&=\mathbb{E}[\bar Z T_a],&\quad M_p(a)&=\mathbb{E}|T_a|^2,\\
 D(a)&=\mathbb{E}[\bar Z C_{a,r}],&\quad B_r(a)&=\mathbb{E}|C_{a,r}|^2.
\end{alignedat}
\end{equation}
Conditioning on $I$ gives
\[
\begin{aligned}
 D(a)&=(1-p)\mathbb{E}[|Z|\min(|Z|,a)],\\
 B_r(a)&=pa^2/r^2+(1-p)\mathbb{E}\min(|Z|,a)^2.
\end{aligned}
\]
Since the active value is independent of the centered Gaussian, $D(a)$ does not depend on $r$. Thus $Z=C_{a,1}+T_a$ gives $L(a)=1-D(a)$. We first take $r=1$. On the support, the mean cross term is $\mathbb{E}[a\bar\xi(Z-a\xi)]=-a^2$. Off the support it is zero when $|Z|\le a$ and equals $a(|Z|-a)$ otherwise. Thus
\[
 \mathbb{E}[\overline{C_{a,1}}T_a]=-pa^2+(1-p)aH_1(a)=-aM_p'(a)/2 .
\]
We suppress the argument $a$ when it is fixed. Taking inner products of $Z=C_{a,1}+T_a$ with the two summands gives $D=B_1+\mathbb{E}[\overline{C_{a,1}}T_a]$ and $L=M_p+\mathbb{E}[\overline{C_{a,1}}T_a]$, since the cross term is real. In particular,
\begin{equation}\label{eq:cross}
 B_1-D=M_p-L=-\mathbb{E}[\overline{C_{a,1}}T_a]=aM_p'(a)/2 .
\end{equation}

\subsubsection{Matching the two codimensions}
Take $V_0=T_a$ or $V_0=C_{a,1}$. At $a_p$, the cross term in~\eqref{eq:cross} vanishes, so~\eqref{eq:DB} gives
\begin{equation}\label{eq:ratio}
 \frac{L(a_p)^2}{M_p(a_p)}=\Delta_\beta(p),\quad
 \frac{D(a_p)^2}{B_1(a_p)}=1-\Delta_\beta(p).
\end{equation}
At $a_p$, the ratios in~\eqref{eq:ratio} equal the energies of the remainder and the clipped part, respectively. These energies sum to one, so comparing them with $d$ and $1-d$ gives the same threshold $d=\Delta_\beta(p)$ for failure and recovery. Since both ratios tend to zero as $a\to\infty$, continuity lets us match any smaller positive codimension fraction at some $a>a_p$. The inequality $M_p'(a)>0$ will give the strict bound on $J_V$ after normalization.

\subsubsection{Checking the derivative}
In real coordinates, the derivative of $\operatorname{clip}_a$ is the identity for $|z|<a$. For $|z|>a$, it is $a/|z|$ times the orthogonal projection onto the subspace of $\mathbb R^\beta$ perpendicular to $z$. Thus the Jacobians of $C_{a,r}$ and $T_a$ are symmetric with eigenvalues in $[0,1]$ almost everywhere. Their squared Frobenius norms are bounded by their traces. Gaussian integration by parts gives $\beta^{-1}\mathbb{E}\operatorname{tr}\nabla_z V=\operatorname{Re}\mathbb{E}\bar ZV$ and hence
\begin{equation}\label{eq:der}
 J_{C_{a,r}}\le D,\quad J_{T_a}\le L .
\end{equation}

\subsection{The Two Sides of the Threshold}
We now use the two ratios in~\eqref{eq:ratio} to construct a descent direction or an approximate certificate with a fixed margin off the support.
\begin{lemma}[Common threshold]\phantomsection\label{le:sides}
Assume~\eqref{eq:criterion} and use independent Bernoulli$(p)$ support indicators.
\begin{enumerate}
\item If $d<\Delta_\beta(p)$, with high probability there exists $\bm h\in\ker\bm A$ such that $D_{\mathcal{S}}(\bm h)<0$.
\item If $d>\Delta_\beta(p)$, there is a fixed $0<r<1$, depending only on $p,d,\beta$, such that for every fixed admissible mark distribution,
\begin{equation}\label{eq:dist}
 \min_{\bm w\in\mathcal{B}_{\mathcal{S}}(\bm \xi,r)}\lVert \bm Q\bm w\rVert_{[2]}\xrightarrow{\mathbb{P}}0.
\end{equation}
\end{enumerate}
\end{lemma}
\begin{IEEEproof} We apply Lemma~\ref{le:match} to a different projection on each side of the threshold.
\subsubsection{Fitting the remainder to the null space}
For the first assertion, take $\xi=s$ and $\bm P=\bm Q$, so $q=d$. The mean contribution of $T_a$ to the directional derivative is $-pa+(1-p)H_1(a)=-M_p'(a)/2$, which is zero at $a_p$ and strictly negative for $a>a_p$. By~\eqref{eq:ratio}, $L^2/M_p>d$ at $a_p$. The ratio tends to zero at infinity since $L$ is bounded. By continuity, there is $a>a_p$ with $L^2/M_p=d$. Set $V=T_a/L$. The moment equalities hold, and~\eqref{eq:cross} and~\eqref{eq:der} yield
\[
 J_V\le 1/L<M_p/L^2=1/q .
\]
Here $L<M_p$ because $M_p'(a)>0$. The ball projection is nonexpansive and commutes with rotations. On $I=0$ and $|z|<a$, the update is $-\sqrt{q/e}\,z$, so the conditional variance condition holds. To evaluate the directional derivative using~\eqref{eq:emp}, use the test $I\operatorname{Re}(\bar s V)+(1-I)|V|$. For fixed $t$, this gives
\[
\ifCLASSOPTIONtwocolumn
\begin{aligned}
 N^{-1}D_{\mathcal{S}}(V(\bm Y,\bm z^t))&\xrightarrow{\mathbb{P}}\frac{-pa+(1-p)H_1(a)}{L}\\
 &=-\frac{M_p'(a)}{2L}<0 .
\end{aligned}
\else
 N^{-1}D_{\mathcal{S}}(V(\bm Y,\bm z^t))\xrightarrow{\mathbb{P}}
 \frac{-pa+(1-p)H_1(a)}{L}=-\frac{M_p'(a)}{2L}<0 .
\fi
\]
Choose $t$ in~\eqref{eq:match} with $\eta=M_p'(a)/(8L(a))$. Since the normalized directional derivative converges to $-4\eta$,~\eqref{eq:lipslope} implies that $\bm h=\bm Q\bm u^{t+1}/\sqrt{e_Nq_N}$ satisfies $D_{\mathcal{S}}(\bm h)/N<-2\eta<0$ with high probability.

\subsubsection{Fitting the clipped part to the row space}
Decreasing $r$ increases the energy on the support but does not change $D$. It is important to choose $r$ before solving for $a$.
For the second assertion, we take $\bm P=\bm H$, so $q=1-d$. At $a_p$, $D^2/B_1>q$. First, choose $r<1$ close enough to one to retain $D^2/B_r>q$ there. Then, we can choose $a>a_p$ with $D^2/B_r=q$ because $D$ is bounded and $B_r$ diverges. Set $V=C_{a,r}/D$. Now $B_r\ge B_1>D$ by~\eqref{eq:cross}, so
\[
 \mathbb{E}\bar ZV=1,\quad \mathbb{E}|V|^2=1/q,\quad J_V\le 1/D<B_r/D^2=1/q .
\]
On $I=1$, the update is affine in $z$ with nonzero slope, and the clipping map again gives equivariance and Lipschitz continuity. We take the approximate certificate
\[
 \bm w=(rD/a)V(\bm Y,\bm z^t)=(r/a)C_{a,r}(\bm Y,\bm z^t).
\]
The vector $\bm w$ equals $\bm\xi$ on $\mathcal{S}$ and has modulus at most $r$ elsewhere. We write $\|\cdot\|_{\mathrm{op}}=\|\cdot\|_{2\to2}$ for the Euclidean operator norm. Since $\bm Q\bm H=0$ and $\|\bm Q\|_{\mathrm{op}}=1$,~\eqref{eq:match} gives $\lVert \bm Q\bm w\rVert_{[2]}<(rD/a)\eta$ with high probability. We may take any fixed $\eta>0$, which proves~\eqref{eq:dist}. The choice of $r$ used only the second moment of $\xi$.

If the construction succeeds for some initialization, the required vector exists for the original data. Thus, averaging over the initialization preserves both probability bounds.
\end{IEEEproof}

For Bernoulli supports, Lemma~\ref{le:sides} proves BP failure below the threshold but gives only an approximate certificate above it.

\section{Uniform Error Bounds on the Null Space}\label{sec:uniform}
Why is a small mean-square error insufficient for recovery? Let $\bm X=\bm Q\bm w$ be the residual of an approximate certificate. For $\bm h\in\mathcal K$, the Cauchy--Schwarz inequality gives
\[
 |\langle\bm X,\bm h\rangle|
 \le\|\bm X\|_{[2]}\,\sqrt N\|\bm h\|_2 .
\]
Lemma~\ref{le:sides} makes $\lVert\bm X\rVert_{[2]}$ small for a minimum-norm residual, but $\sqrt N\|\bm h\|_2$ can diverge even under~\eqref{eq:criterion}. On an $m\times m$ grid, let $\bm v$ and $\bm u$ indicate row zero and column zero, respectively. Summing a geometric progression gives $\bm F\bm v=\bm u$ for the normalized two-dimensional DFT $\bm F$. For $\bm A=[\bm I_{m^2}\ \bm F]$ with $N=2m^2$, Proposition~\ref{pr:frames} gives $L_4(\bm T)^4=1/(8N)$, yet the null vector $\bm h=(\bm u,-\bm v)/(2m)\in\mathcal K$ satisfies $\sqrt N\|\bm h\|_2=\sqrt m$. Indeed, $\|2m\bm h\|_{[2]}=1/\sqrt m$ but $\langle 2m\bm h,\bm h\rangle=1$.

To control these inner products, we use the $\ell_4$ norm bound to represent all of $\mathcal K$ using just $N$ vectors. For $0\le j<N$, set $\bm v_j=-\bm T\bm e_j/d_N$. Since $\bm H\bm h=0$ for every $\bm h\in\mathcal{K}$, we have
\begin{equation}\label{eq:columnsnull}
\ifCLASSOPTIONtwocolumn
\begin{gathered}
 \bm h=\sum_{j=0}^{N-1} h_j\bm v_j,\quad \sum_{j=0}^{N-1}|h_j|\le1,\\
 \max_j\|\bm v_j\|_4\le C N^{-1/4}.
\end{gathered}
\else
 \bm h=\sum_{j=0}^{N-1} h_j\bm v_j,\quad
 \sum_{j=0}^{N-1}|h_j|\le1,\quad
 \max_j\|\bm v_j\|_4\le C N^{-1/4}.
\fi
\end{equation}
Indeed, the sum is $-d_N^{-1}\bm T\bm h=\bm h$, and the norm bound follows from $d_N\to d>0$. The triangle inequality immediately gives
\begin{equation}\label{eq:fourcol}
 \sup_{\bm h\in\mathcal{K}}\|\bm h\|_\infty
 \le\sup_{\bm h\in\mathcal{K}}\|\bm h\|_4\le C N^{-1/4}.
\end{equation}
Lemma~\ref{le:head} uses the representation~\eqref{eq:columnsnull} to control large coordinates, and Lemma~\ref{le:gap} uses~\eqref{eq:fourcol} to control thinning.

\subsection{A Finite Approximation for Large Coordinates}
If we bound every coordinate of a random residual separately, taking the largest of the bounds typically costs a factor $\sqrt{\log N}$. To avoid this loss, we split the coordinates of the test vector $\bm h$ at $u/N$. Below the cutoff, we use mean square. Above it, we need a bound that becomes small as $u$ increases, uniformly for large $N$.
\begin{lemma}[Uniform inner product bound]\phantomsection\label{le:head}
Assume~\eqref{eq:columnsnull}. Suppose that for every deterministic $\bm v\ne0$ and $t>0$,
\begin{equation}\label{eq:sg}
 \mathbb{P}\{|\langle \bm X, \bm v\rangle|>t\}\le4\exp[-t^2/(K^2\|\bm v\|_2^2)]
\end{equation}
for a random vector $\bm X\in\mathbb{F}^N$ and a constant $K$ independent of $N$. For fixed $u\ge2$ and all sufficiently large $N$,
\begin{equation}\label{eq:head}
 \mathbb{E}\sup_{\bm h\in\mathcal{K}}|\langle \bm X, \bm h\rangle|\le
 \sqrt u\,\mathbb{E}\lVert \bm X\rVert_{[2]}+CKu^{-1/8}\sqrt{\log(\mathrm e u)} ,
\end{equation}
where $\mathrm e=\exp(1)$ and $C$ depends only on the constant in~\eqref{eq:columnsnull} and the field. The left-hand side of~\eqref{eq:head} tends to zero if $\mathbb{E}\lVert \bm X\rVert_{[2]}\to0$.
\end{lemma}
\begin{IEEEproof}
We clip the coordinates of $\bm h$ at $u/N$ and restore the excess in layers:
\begin{equation}\label{eq:layer}
 \bm h=\operatorname{clip}_{u/N}(\bm h)+\sum_{j\ge0}\bm V_{2^ju}(\bm h),
\end{equation}
where $\bm V_b(\bm h)=\operatorname{clip}_{2b/N}(\bm h)-\operatorname{clip}_{b/N}(\bm h)$. For the first term, we use $\|\operatorname{clip}_{u/N}(\bm h)\|_2^2\le(u/N)\|\bm h\|_1$, which bounds its contribution by $\sqrt u\,\lVert \bm X\rVert_{[2]}$. By~\eqref{eq:fourcol}, only layers with $b\le C N^{3/4}$ matter. Only entries of $\bm h$ exceeding $b/N$ in modulus contribute to the support $\operatorname{supp}\bm V_b(\bm h)$, so its size is at most $k_b=N/b$. Hence,
\begin{equation}\label{eq:sparse}
\ifCLASSOPTIONtwocolumn
\begin{gathered}
 |\operatorname{supp}\bm V_b(\bm h)|\le k_b,\\
 \|\bm V_b(\bm h)\|_\infty\le1/k_b,\quad \|\bm V_b(\bm h)\|_2\le1/\sqrt{k_b}.
\end{gathered}
\else
 |\operatorname{supp}\bm V_b(\bm h)|\le k_b,\quad
 \|\bm V_b(\bm h)\|_\infty\le1/k_b,\quad \|\bm V_b(\bm h)\|_2\le1/\sqrt{k_b}.
\fi
\end{equation}
For a single layer, an approximation in Euclidean norm alone would make poor use of its small support. We first approximate $\bm h$ in $\ell_4$. Then, we restrict the error to the coordinates where one of the two layer vectors is nonzero.

\subsubsection{Averages of centered projection columns}
In the real case,~\eqref{eq:columnsnull} puts $\bm h$ in the convex hull of $0$ and $\pm\bm v_j$. In the complex case, we use $0$, $\pm\sqrt2\,\bm v_j$ and $\pm\mathrm i\sqrt2\,\bm v_j$, where $\mathrm i^2=-1$. Assign weights $|\operatorname{Re} h_j|/\sqrt2$ and $|\operatorname{Im}h_j|/\sqrt2$ to the corresponding signed vectors. Their sum over $j$ is at most $\|\bm h\|_1$, and we put any unused weight at zero. In either field, the resulting random vector has mean $\bm h$ and $\ell_4$ norm at most $C N^{-1/4}$.

Let $\widehat{\bm h}$ be the average of $m$ independent draws $\bm a_l$ from this distribution and let $\bm a'_l$ be independent copies. By Jensen's inequality for conditional expectations and symmetry of the differences, with independent uniform signs $\epsilon_l$,
\[
 \mathbb{E}\|\widehat{\bm h}-\bm h\|_4^4
 \le m^{-4}\mathbb{E}\Big\|\sum_{l=0}^{m-1}\epsilon_l(\bm a_l-\bm a_l')\Big\|_4^4 .
\]
In the expansion of $\mathbb{E}_\epsilon|\sum_l\epsilon_l x_l|^4$, only paired indices remain. Their contribution is at most $3(\sum_l|x_l|^2)^2$ in either field. Applying this estimate at each coordinate gives
\begin{equation}\label{eq:maurey}
 \begin{aligned}
 \mathbb{E}\|\widehat{\bm h}-\bm h\|_4^4
 &\le \frac{3}{m^4}\sum_i\mathbb{E}\Big(\sum_l|a_{l,i}-a'_{l,i}|^2\Big)^2\\
 &\le \frac{3}{m^3}\sum_l\mathbb{E}\|\bm a_l-\bm a'_l\|_4^4
 \le \frac{C}{Nm^2}.
 \end{aligned}
\end{equation}
The second line uses the Cauchy--Schwarz inequality in the draw index $l$ and the $\ell_4$ norm bound in~\eqref{eq:columnsnull}.

\subsubsection{Counting averages, not samples}
We count the distinct averages. Each average is determined by the multiplicities of at most $4N+1$ vectors. Since these counts sum to $m$, the set $\mathcal{A}_m$ of all averages satisfies
\begin{equation}\label{eq:entropy}
 \begin{gathered}
 |\mathcal{A}_m|\le \binom{4N+m}{m},\\
 \log(2|\mathcal{A}_m|)\le Cm\log(\mathrm e N/m),\quad 1\le m\le N .
 \end{gathered}
\end{equation}
Counting ordered samples would introduce an extra $\log N$. By~\eqref{eq:maurey}, the $\ell_4$ balls centered at $\mathcal{A}_m$ of radius $C N^{-1/4}m^{-1/2}$ cover $\mathcal{K}$. From each ball meeting $\mathcal{K}$, choose one point of the intersection. These representatives form $\mathcal{H}_m\subset\mathcal{K}$. Every $\bm h$ has a representative $\bm h'$ within twice the radius. Using $\bm h'$ instead of the center preserves~\eqref{eq:sparse}.

\subsubsection{Choosing the layer resolution}
The difference of two layer vectors has at most $2k_b$ nonzeros. By H{\"o}lder's inequality and the nonexpansiveness of clipping,
\[
 \|\bm V_b(\bm h)-\bm V_b(\bm h')\|_2
 \le 2(2k_b)^{1/4}\|\bm h-\bm h'\|_4\le C b^{-1/4}m^{-1/2}.
\]
The layer norm is at most $k_b^{-1/2}$. To make the error smaller, $m$ should exceed $k_b b^{-1/2}$, whereas counting the representatives favors $m$ below $k_b$. We choose their geometric mean, rounded up:
\[
 m=\lceil k_b b^{-1/4}\rceil=\lceil N b^{-5/4}\rceil .
\]
Since $b\le C N^{3/4}$, $Nb^{-5/4}$ is at least $cN^{1/16}$. Substitution in~\eqref{eq:entropy} and the layer error bound gives
\begin{equation}\label{eq:balance}
 \begin{aligned}
 \log(2|\mathcal{H}_m|)&\le Ck_b b^{-1/4}\log(\mathrm e b),\\
 \|\bm V_b(\bm h)-\bm V_b(\bm h')\|_2&\le Cb^{-1/8}/\sqrt{k_b}.
 \end{aligned}
\end{equation}

\subsubsection{Bounding the representatives and the errors}
For $m_0$ fixed vectors of norm at most $a$, the expected maximum absolute inner product with $\bm X$ is at most $CKa\sqrt{\log(2m_0)}$. This follows by integrating the union bound from~\eqref{eq:sg}, splitting at $Ka\sqrt{\log(4m_0)}$. Hence~\eqref{eq:sparse} and~\eqref{eq:balance} imply
\[
 \mathbb{E}\max_{\bm h'\in\mathcal{H}_m}|\langle \bm X, \bm V_b(\bm h')\rangle|\le CK b^{-1/8}\sqrt{\log(\mathrm e b)} .
\]
The errors in~\eqref{eq:balance} need not form a finite set. However, they are supported on at most $\min(N,\lceil2k_b\rceil)$ coordinates. Write $\|\bm X\|_{(s)}=\max_{|J|\le s}\|\bm X_J\|_2$ for the Euclidean norm of the $s$ largest entries in modulus. The coordinate tails give, for $v>0$,
\[
 \mathbb{E}\|\bm X\|_{(s)}^2\le sv+\sum_i\mathbb{E}(|X_i|^2-v)_+\le sv+4NK^2\mathrm e^{-v/K^2}.
\]
We set $s=\min(N,\lceil2k_b\rceil)$ and $v=K^2\log(\mathrm e N/s)$ to obtain
\[
 \mathbb{E}\|\bm X\|_{(s)}\le CK\sqrt{k_b\log(\mathrm e b)}.
\]
By the Cauchy--Schwarz inequality, the supremum over the errors is at most the product of $\|\bm X\|_{(s)}$ and the second bound in~\eqref{eq:balance}. Thus, the expected supremum over the errors also admits the bound $CK b^{-1/8}\sqrt{\log(\mathrm e b)}$. In total, the layers contribute at most
\[
 CK u^{-1/8}\sqrt{\log(\mathrm e u)}
 \sum_{j\ge0}2^{-j/8}\sqrt{1+j}.
\]
The series converges. Adding the clipped part proves~\eqref{eq:head}. We first let $N\to\infty$ with $u$ fixed. Then, we let $u\to\infty$.
\end{IEEEproof}

Under~\eqref{eq:sg}, Lemma~\ref{le:head} turns a vanishing mean-square error into uniform control of inner products over $\mathcal K$.

\subsection{Choosing the Residual After the Iteration}
If we use the last iterate in Lemma~\ref{le:match}, its Lipschitz constant may grow with the number of steps. This is a problem in~\eqref{eq:head}, where $K$ must stay bounded as the mean-square error decreases. We use the iteration only to bound the distance in~\eqref{eq:dist} and choose the residual by convex projection.

\begin{lemma}[Uniform certificate estimate]\phantomsection\label{le:uniform}
Under~\eqref{eq:criterion}, if $d>\Delta_\beta(p)$, there is $0<\rho<1$ such that for independent Bernoulli$(p)$ support indicators and uniform signs or phases,
\begin{equation}\label{eq:uniform}
 \mathbb{E}\mathcal{E}(\mathcal{S},\bm s)\longrightarrow0,
\end{equation}
where
\[
 \mathcal{E}(\mathcal{S},\bm s)=\sup_{\bm h\in\mathcal{K}}
 \{|\langle \bm s_{\mathcal{S}}, \bm h_{\mathcal{S}}\rangle|-\rho\|\bm h_{\mathcal{S}^c}\|_1\}.
\]
\end{lemma}
\begin{IEEEproof} We choose the residual by minimizing its norm over a convex set.
\subsubsection{A Lipschitz substitute for the prescribed values}
We first smooth the signs or phases. Take $r$ from Lemma~\ref{le:sides}. Let $G$ be a standard Gaussian over $\mathbb{F}$, independent of the Gaussian input $Z$ in Lemma~\ref{le:match}. For $b>0$, set
\[
 \xi=\phi_b(G)=\frac{\operatorname{clip}_1(bG)}{(\mathbb{E}|\operatorname{clip}_1(bG)|^2)^{1/2}},\quad s=G/|G| .
\]
The value at zero is immaterial for $s$. The map $\phi_b$ is odd, equivariant, bounded and Lipschitz. Its output has unit second moment. Independence of radius and direction gives $\mathbb{E}[\xi\mid s]=\mu_b s$, where $\mu_b=\mathbb{E}|\xi|\to1$ as $b\to\infty$ by dominated convergence. Fix a finite $b$ with $\mu_b>r$. This order of choices is possible since $r$ does not depend on the distribution of the modulus. This smoothing lets us apply Gaussian concentration in both fields.

\subsubsection{The closest point in the projected constraint set}
Take independent copies $G_i$ of $G$, independent of $\mathcal S$, and set $\bm G=(G_i)_{i=0}^{N-1}$, $\xi_i=\phi_b(G_i)$ and $s_i=G_i/|G_i|$. We write $\bm P_{\mathcal{S}}$ for the coordinate projection that sets entries outside $\mathcal{S}$ to zero and define
\[
 \mathcal{D}_{\mathcal{S}}=\{\bm Q\bm z:\bm z_{\mathcal{S}}=0,\ \|\bm z\|_\infty\le r\}.
\]
The set $\mathcal D_{\mathcal S}$ collects the contributions from outside $\mathcal S$. Adding the contribution from $\mathcal S$ and using the symmetry $\mathcal D_{\mathcal S}=-\mathcal D_{\mathcal S}$ gives
\[
 \bm Q\mathcal{B}_{\mathcal{S}}(\bm \xi,r)=\bm Q\bm P_{\mathcal S}\bm \xi-\mathcal{D}_{\mathcal S}.
\]
As $\mathcal{D}_{\mathcal S}$ is compact and convex, the unique minimum-norm element of $\bm Q\mathcal B_{\mathcal S}(\bm\xi,r)$ is
\[
 \bm X=\bm Q\bm P_{\mathcal S}\bm \xi-\Pi_{\mathcal{D}_{\mathcal S}}(\bm Q\bm P_{\mathcal S}\bm \xi),
\]
where $\Pi_{\mathcal D}(\bm x)$ denotes the Euclidean projection of $\bm x$ onto $\mathcal D$. In particular, $\bm X=\bm Q\bm w$ for some $\bm w\in\mathcal B_{\mathcal S}(\bm\xi,r)$. By~\eqref{eq:dist}, $\lVert \bm X\rVert_{[2]}\xrightarrow{\mathbb{P}}0$. With $\|f\|_\infty=\sup_x|f(x)|$, we have $\lVert \bm X\rVert_{[2]}\le\lVert \bm P_{\mathcal{S}}\bm \xi\rVert_{[2]}\le\|\phi_b\|_\infty$, so $\mathbb{E}\lVert \bm X\rVert_{[2]}\to0$.

\subsubsection{A bound independent of the number of iterations}
Let $\Pi$ denote the Euclidean projection onto a closed convex set. The two projection inequalities are
\[
\begin{aligned}
 \operatorname{Re}\langle \bm x-\Pi\bm x,\Pi\bm y-\Pi\bm x\rangle&\le0,\\
 \operatorname{Re}\langle \bm y-\Pi\bm y,\Pi\bm x-\Pi\bm y\rangle&\le0.
\end{aligned}
\]
Adding the two projection inequalities gives
\[
 \operatorname{Re}\langle \Pi\bm x-\Pi\bm y, \bm x-\bm y\rangle\ge\|\Pi\bm x-\Pi\bm y\|_2^2 .
\]
Expanding the square and bounding the cross term yields
\[
\ifCLASSOPTIONtwocolumn
\begin{aligned}
 &\|(\bm x-\Pi\bm x)-(\bm y-\Pi\bm y)\|_2^2\\
 &\quad\le\|\bm x-\bm y\|_2^2-\|\Pi\bm x-\Pi\bm y\|_2^2 .
\end{aligned}
\else
 \|(\bm x-\Pi\bm x)-(\bm y-\Pi\bm y)\|_2^2
 \le\|\bm x-\bm y\|_2^2-\|\Pi\bm x-\Pi\bm y\|_2^2 .
\fi
\]
Thus $\bm I-\Pi$ is nonexpansive. Conditional on $\mathcal{S}$, the map from $\bm G$ to $\bm X$ is therefore $\operatorname{Lip}(\phi_b)$-Lipschitz and odd. For fixed $\bm v$, the real and imaginary parts of $\langle \bm X, \bm v\rangle$ have conditional mean zero and Lipschitz constants at most $\operatorname{Lip}(\phi_b)\|\bm v\|_2$. Gaussian concentration~\cite{boucheron}, applied to the parts with threshold $t/\sqrt2$, yields~\eqref{eq:sg} with $K=2\operatorname{Lip}(\phi_b)$, uniformly in $\mathcal{S}$. Averaging and applying Lemma~\ref{le:head}, we get
\begin{equation}\label{eq:dual}
 \mathbb{E}\sup_{\bm h\in\mathcal{K}}|\langle \bm X, \bm h\rangle|\to0 .
\end{equation}

\subsubsection{Returning to the original signs or phases}
Since $\bm Q\bm h=\bm h$ for $\bm h\in\mathcal{K}$, the first inequality in~\eqref{eq:basic} with $\bm s$ replaced by $\bm \xi$ gives
\[
 \sup_{\bm h\in\mathcal{K}}\{|\langle \bm \xi_{\mathcal{S}}, \bm h_{\mathcal{S}}\rangle|-r\|\bm h_{\mathcal{S}^c}\|_1\}
 \le\sup_{\bm h\in\mathcal{K}}|\langle \bm X, \bm h\rangle|.
\]
Write $F(\bm\xi)$ for the left side at fixed $\mathcal{S}$. It is a supremum of convex functions of $\bm\xi$, so conditioning on $(\mathcal{S},\bm s)$ gives
\[
 F(\mu_b\bm s)\le\mathbb{E}[F(\bm\xi)\mid\mathcal{S},\bm s]
 \le \mathbb{E}\big[\sup_{\bm h\in\mathcal{K}}|\langle \bm X, \bm h\rangle|\mid\mathcal{S},\bm s\big].
\]
The suprema are measurable by compactness and continuity. Dividing the inequality by $\mu_b$ changes $r$ to $\rho=r/\mu_b<1$. Taking expectations and applying~\eqref{eq:dual} proves~\eqref{eq:uniform}.
\end{IEEEproof}

By homogeneity, Lemma~\ref{le:uniform} gives~\eqref{eq:aim} for all null vectors with the same vanishing error $\varepsilon_N=\mathcal E(\mathcal S,\bm s)$.

\section{Proof of Theorem~\ref*{th:main}}\label{sec:finish}
The error in~\eqref{eq:aim} is nonnegative since $\bm 0\in\mathcal K$. To absorb it, we must rule out null vectors with nearly all their $\ell_1$ mass on the random support.

\subsection{Mass Outside a Random Support}
The next bound depends only on the support, not on the signs or phases.

\begin{lemma}[Off-support mass]\phantomsection\label{le:gap}
Suppose~\eqref{eq:criterion} holds, $d>\Delta_\beta(p)$ and $\mathcal{S}$ has independent Bernoulli$(p)$ indicators. There is a constant $\tau>0$ such that with high probability
\begin{equation}\label{eq:gap}
 \|\bm h_{\mathcal{S}^c}\|_1\ge \tau\|\bm h\|_1\quad(\bm h\in\ker\bm A).
\end{equation}
\end{lemma}
\begin{IEEEproof} We obtain the support by thinning a larger random set.
\subsubsection{Generate more coordinates than we need}
Choose $p_1>p$ with $d>\Delta_\beta(p_1)$. We form a Bernoulli$(p_1)$ support $\mathcal{T}$. Retain each element independently with probability $\alpha=p/p_1$ using indicators $\zeta_i$ independent of $\mathcal{T}$. The retained set has the law of $\mathcal{S}$. A vector concentrated on $\mathcal{S}$ must already have been concentrated on $\mathcal{T}$. For $b>0$, we define
\[
 \begin{aligned}
 \mathcal{K}_b(\mathcal{T})&=\{\bm h\in\mathcal{K}:\|\bm h_{\mathcal{T}^c}\|_1\le b\},\\
 w_b(\mathcal{T})&=\mathbb{E}_{\bm s}\sup_{\bm h\in\mathcal{K}_b(\mathcal{T})}
             \operatorname{Re}\langle \bm s_{\mathcal{T}}, \bm h_{\mathcal{T}}\rangle .
 \end{aligned}
\]
The signs or phases in $w_b(\mathcal T)$ are auxiliary and independent of the thinning. By Lemma~\ref{le:uniform} at $p_1$, for some $\rho_1<1$ and the corresponding error $\mathcal{E}_1$,
\begin{equation}\label{eq:width}
 w_b(\mathcal{T})\le \rho_1 b+e(\mathcal{T}),
\end{equation}
where $e(\mathcal{T})=\mathbb{E}_{\bm s}\mathcal{E}_1(\mathcal{T},\bm s)\ge0$ and $\mathbb{E}_{\mathcal{T}}e(\mathcal{T})\to0$. Indeed, the penalty $\rho_1\|\bm h_{\mathcal{T}^c}\|_1$ is at most $\rho_1b$ for all $\bm h\in\mathcal K_b(\mathcal T)$.
We use the certificate estimate at $p_1$ only to prove~\eqref{eq:width}. We will now compare the fluctuations caused by thinning with the supremum defining $w_b$.

\subsubsection{The gain from choosing the vector after thinning}
We fix $\mathcal{T}$ and take all suprema in this step over $\mathcal{K}_b(\mathcal{T})$. The expected retained mass of one fixed vector is at most $\alpha$. The supremum $\Psi$ measures the largest retained mass after thinning. We claim that
\begin{equation}\label{eq:thin}
 \begin{gathered}
 \Psi(\bm \zeta)=\sup_{\bm h}\sum_{i\in\mathcal{T}}\zeta_i|h_i|,\\
 \mathbb{E}_{\bm \zeta}\Psi\le\alpha+C_\beta w_b(\mathcal{T}),\quad C_1=2,\quad C_2=\pi .
 \end{gathered}
\end{equation}
Take an independent copy $\bm \zeta'$ and independent uniform real signs $\bm \epsilon$. By Jensen's inequality and the symmetry of each independent difference,
\begin{align*}
 \mathbb{E}_{\bm \zeta}\Psi-\alpha
 &\le \mathbb{E}_{\bm \zeta,\bm \zeta'}\sup_{\bm h}\sum_{i\in\mathcal{T}}(\zeta_i-\zeta_i')|h_i|\\
 &\le 2\mathbb{E}_{\bm \zeta,\bm \epsilon}\sup_{\bm h}\sum_{i\in\mathcal{T}}\epsilon_i\zeta_i|h_i|
 \le 2\mathbb{E}_{\bm \epsilon}\sup_{\bm h}\sum_{i\in\mathcal{T}}\epsilon_i|h_i|.
\end{align*}
For the last step, condition on the retained positions and their signs. Adding back the missing independent mean-zero terms cannot decrease the expected supremum.

The last process still contains $|h_i|$ instead of a linear functional of $h_i$. We can remove the modulus by first projecting onto a random real line and then applying the real contraction inequality. Here are the details for both fields.
Let $m_\beta=\mathbb{E}|\operatorname{Re} s_i|$, so $m_1=1$ and $m_2=2/\pi$. Write $a_i(\bm h)=\operatorname{Re}(\bar s_i h_i)$. Rotational invariance gives $\mathbb{E}_{\bm s}|a_i(\bm h)|=m_\beta|h_i|$. Thus
\begin{align*}
 m_\beta\mathbb{E}_{\bm \epsilon}\sup_{\bm h}\sum_{i\in\mathcal{T}}\epsilon_i|h_i|
 &\le\mathbb{E}_{\bm s,\bm \epsilon}\sup_{\bm h}\sum_{i\in\mathcal{T}}\epsilon_i|a_i(\bm h)|\\
 &\le\mathbb{E}_{\bm s,\bm \epsilon}\sup_{\bm h}\sum_{i\in\mathcal{T}}\epsilon_i a_i(\bm h)=w_b(\mathcal{T}).
\end{align*}
For the second inequality, fix all signs except $\epsilon_i$ and let $c(\bm h)$ be the sum over the other coordinates. Twice the average over that sign equals
\begin{align*}
 &\sup_{\bm h,\bm h'}\{c(\bm h)+c(\bm h')+|a_i(\bm h)|-|a_i(\bm h')|\}\\
 &\quad\le\sup_{\bm h,\bm h'}\{c(\bm h)+c(\bm h')+|a_i(\bm h)-a_i(\bm h')|\}.
\end{align*}
Interchanging $\bm h,\bm h'$ removes the last absolute value on the right. This replaces $|a_i|$ by $a_i$ for one coordinate. Repeat for all coordinates and use that $\epsilon_i s_i$ have the same joint law as $s_i$. This proves~\eqref{eq:thin} with $C_\beta=2/m_\beta$.

\subsubsection{Concentration under thinning}
It remains to show that $\Psi$ concentrates uniformly in $\mathcal{T}$. Equation~\eqref{eq:fourcol} gives
\begin{equation}\label{eq:rad}
 \sup_{\bm h\in\mathcal{K}}\|\bm h\|_2^2\le\sup_{\bm h\in\mathcal{K}}\|\bm h\|_1\|\bm h\|_\infty\le C N^{-1/4}=o(1) .
\end{equation}
Let $\bm \zeta^{(i)}$ resample coordinate $i$. For each $\bm \zeta$, choose a maximizer $\bm h(\bm \zeta)$ in~\eqref{eq:thin}. Testing it after resampling shows that
\[
 (\Psi(\bm \zeta)-\Psi(\bm \zeta^{(i)}))_+\le|h_i(\bm \zeta)|.
\]
The same maximizer works for every $i$. By the Efron--Stein inequality~\cite{boucheron} and exchangeability,
\begin{align*}
 \operatorname{Var}_{\bm \zeta}\Psi
 &\le\tfrac12\sum_{i\in\mathcal{T}}\mathbb{E}(\Psi(\bm \zeta)-\Psi(\bm \zeta^{(i)}))^2\\
 &=\sum_{i\in\mathcal{T}}\mathbb{E}(\Psi(\bm \zeta)-\Psi(\bm \zeta^{(i)}))_+^2\\
 &\le\mathbb{E}\sum_{i\in\mathcal{T}}|h_i(\bm\zeta)|^2\le C N^{-1/4} .
\end{align*}
The order of the maximum and the sum matters here. Summing separate worst-case bounds on $|h_i|^2$ would give only an $O(N^{1/2})$ bound.

\subsubsection{A fixed loss of mass}
Put $\delta=1-\alpha$ and choose $0<b<\min(\delta/4,\delta/(8C_\beta))$. With high probability, $C_\beta e(\mathcal{T})\le\delta/8$ by~\eqref{eq:width}. For each such $\mathcal{T}$,
\[
 \mathbb{E}_{\bm\zeta}\Psi\le1-\delta+C_\beta \rho_1b+C_\beta e(\mathcal{T})\le 1-3\delta/4 .
\]
Chebyshev's inequality bounds the conditional probability of $\Psi>1-\delta/2$ by $C N^{-1/4}/\delta^2=o(1)$. On the complementary event, take any null vector of unit $\ell_1$ norm. If it lies outside $\mathcal{K}_b(\mathcal{T})$, it already has mass greater than $b$ outside $\mathcal{T}$, hence outside $\mathcal{S}$. If it belongs to $\mathcal{K}_b(\mathcal{T})$, its retained mass is at most $\Psi$, leaving at least $\delta/2>b$ outside $\mathcal{S}$. Homogeneity proves~\eqref{eq:gap} with $\tau=b$.
\end{IEEEproof}

This off-support mass gives the uniform margin needed to absorb the error in~\eqref{eq:aim}.

\subsection{Exact BP Recovery and Strict Failure}\label{sec:both}
Suppose $d>\Delta_\beta(p)$. On the event in Lemma~\ref{le:gap}, Lemma~\ref{le:uniform} at the original inclusion probability $p$ gives, for every $\bm h\in\ker\bm A$,
\begin{align}
 \|\bm x+\bm h\|_1-\|\bm x\|_1
 &\ge D_{\mathcal{S}}(\bm h)\notag\\
 &\ge(1-\rho)\|\bm h_{\mathcal{S}^c}\|_1-\mathcal{E}(\mathcal{S},\bm s)\|\bm h\|_1\notag\\
 &\ge[(1-\rho)\tau-\mathcal{E}(\mathcal{S},\bm s)]\|\bm h\|_1 .\label{eq:margin}
\end{align}
The first inequality in~\eqref{eq:margin} follows from convexity. The coefficient of $\|\bm h\|_1$ in the last line is at least $(1-\rho)\tau/2$ with high probability by Markov's inequality. Thus BP recovers $\bm x$ exactly. If $d<\Delta_\beta(p)$, Lemma~\ref{le:sides} supplies $\bm h$ with $D_{\mathcal{S}}(\bm h)<0$. Then $\bm x+t\bm h$ is feasible with strictly smaller $\ell_1$ norm for all sufficiently small $t>0$, so BP fails to recover $\bm x$. The step size may depend on the amplitudes, but the direction does not.

\subsection{Uniform Sampling of Exactly \texorpdfstring{$k$}{k} Coordinates}\label{sec:fixed}
Even with inclusion probability $k/N$, conditioning on exactly $k$ active coordinates costs a factor of order $\sqrt N$ in the error bound. Instead, we change the inclusion probability slightly while staying on the same side of the threshold.
Use the same full vector of signs or phases for nested supports. For $\mathcal{S}\subseteq\mathcal{T}$,
\begin{equation}\label{eq:mono}
 D_{\mathcal{S}}(\bm h)-D_{\mathcal{T}}(\bm h)=\sum_{i\in\mathcal{T}\setminus\mathcal{S}}(|h_i|-\operatorname{Re}(\bar s_i h_i))\ge0 .
\end{equation}
Here $p_+$ and $p_-$ denote inclusion probabilities just above and below $p$, respectively. On the recovery side, choose $p_+>p$ with $d>\Delta_\beta(p_+)$. Draw a uniform permutation of $\mathcal{I}_N$ and an independent count $J\sim\operatorname{Bin}(N,p_+)$, the number of successes in $N$ independent Bernoulli$(p_+)$ trials. The first $k$ positions of the permutation form a uniform $k$-set and its first $J$ positions a Bernoulli$(p_+)$ support. Since $J\ge k$ with high probability, the lower bound on the directional derivative transfers to the $k$-set by~\eqref{eq:mono}. On the failure side, take $p_-<p$ with $d<\Delta_\beta(p_-)$. Repeat the construction with $J\sim\operatorname{Bin}(N,p_-)$. Now $J\le k$ with high probability, and the descent direction remains valid.

For prescribed group counts, we use independent permutations and $\operatorname{Bin}(n_\ell,p_\pm)$ counts in the groups of lengths $n_\ell$. As each $n_\ell\to\infty$ and $k_\ell/n_\ell\to p$, the inclusions hold simultaneously with high probability for a fixed number of groups. Equation~\eqref{eq:mono} applies to their union. This completes the proof of Theorem~\ref{th:main} and its extension to prescribed group counts.\hfill\IEEEQED

\section{Conclusion}\label{sec:end}
The $\ell_4$ norm bound on the columns of the centered row-space projection yields the Gaussian phase transition for BP over $\mathbb R$ and $\mathbb C$. With a uniformly random support and independent uniform signs or phases, BP recovers the signal exactly if $d>\Delta_\beta(p)$ and fails to recover it if $d<\Delta_\beta(p)$, in each case with high probability. Examples include equiangular tight frames, fixed unions of mutually unbiased bases, uniformly subsampled Fourier and Hadamard transforms, and Gaussian, Rademacher, and uniform-phase matrices.

The columns of $\bm T$ determine the Gaussian limit of a finite iteration and represent every $\bm h\in\mathcal K$ as in~\eqref{eq:columnsnull}. This representation turns a mean-square approximation into the strict growth in~\eqref{eq:growth}. For Fourier measurements, a single row ordering gives the Gaussian threshold at every limiting measurement ratio in $(0,1)$.

Several directions remain. Under bounded measurement noise, it is natural to ask whether related projection criteria yield sharp phase transitions for stable recovery by basis pursuit denoising and characterize the asymptotic risk of the least absolute shrinkage and selection operator (LASSO). The direct-sum example in Section~\ref{sec:limits} already shows that the $\ell_4$ norm bound is sufficient but not necessary. Both blocks have the Gaussian threshold even though the smaller block violates the bound in the ambient dimension. This suggests seeking local projection criteria that also apply when the relevant subspaces do not split into disjoint blocks. A further goal is to identify non-block-separable structured matrices that violate~\eqref{eq:criterion} and determine whether they retain the Gaussian phase transition.

\appendices
\section{Projection Approximation: Proof of Lemma~\ref{le:match}}\label{app:se}
The proof proceeds in three stages. Sections~\ref{app:stats} and~\ref{app:graphs} show that the limiting polynomial statistics depend only on the dimension fraction of the projection. Sections~\ref{app:regression} and~\ref{app:coupling} identify this common limit by analyzing a Haar projection. Sections~\ref{app:lipschitz} and~\ref{app:steps} extend the result to Lipschitz updates and establish the required approximation in a fixed number of steps.

\subsection{Joint Limit of the Iterates}
By~\eqref{eq:criterion}, \eqref{eq:flat} and the definition of $\bm W$ in~\eqref{eq:W}, we have
\begin{equation}\label{eq:quadratic}
\ifCLASSOPTIONtwocolumn
\begin{gathered}
 \bm W^*=\bm W,\quad \bm W^2=\bm I_N+\nu_N\bm W,\\
 \|\bm W\|_{\mathrm{op}}\le C,\quad L_4(\bm W)=L_4(\bm W^*)\le\delta_N,
\end{gathered}
\else
 \bm W^*=\bm W,\quad \bm W^2=\bm I_N+\nu_N\bm W,\quad
 \|\bm W\|_{\mathrm{op}}\le C,\quad L_4(\bm W)=L_4(\bm W^*)\le\delta_N,
\fi
\end{equation}
where $\nu_N=(1-2e_N)/\sqrt{e_Nq_N}$ and $\delta_N=C N^{-1/4}$. The projection identity $\bm P^2=\bm P$ gives the formula for $\bm W^2$. Taking the trace and using $\operatorname{tr}\bm W=0$ gives $N^{-1}\operatorname{tr}\bm W^2=1$.

The argument applies both to the Lipschitz update in Lemma~\ref{le:match} and to equivariant polynomial updates. In either case, we require
\begin{equation}\label{eq:orth}
\ifCLASSOPTIONtwocolumn
\begin{gathered}
 \mathbb{E}\bar Z f(Y,Z)=0,\quad \mathbb{E}|f(Y,Z)|^2=1,\\
 \mathbb{E}|f(Y,Z)-\mathbb{E}[f(Y,Z)\mid Y]|^2>0.
\end{gathered}
\else
 \mathbb{E}\bar Z f(Y,Z)=0,\quad \mathbb{E}|f(Y,Z)|^2=1,\quad
 \mathbb{E}|f(Y,Z)-\mathbb{E}[f(Y,Z)\mid Y]|^2>0.
\fi
\end{equation}
Let $\mathsf{U}_0$ be an independent standard Gaussian. We define a centered jointly Gaussian sequence $(Z_j)_{j\ge0}$ independent of $(Y,\mathsf{U}_0)$ by the recursion
\begin{equation}\label{eq:rec}
 \mathsf{U}_{j+1}=f(Y,Z_j),\quad \mathbb{E}\bar Z_i Z_j=\mathbb{E}\overline{\mathsf{U}_i}\mathsf{U}_j .
\end{equation}
Over $\mathbb{C}$, impose $\mathbb{E} Z_i Z_j=0$ for all $i,j$. The right side uses only earlier fields and defines a positive semidefinite Gram matrix with unit diagonal. The same $Y$ is used throughout the recursion. For fixed $t$, we will prove
\begin{equation}\label{eq:joint}
 \frac1N\sum_i\psi(Y_i,u_i^0,z_i^0,\ldots,z_i^t)
 \xrightarrow{\mathbb{P}} \mathbb{E}\psi(Y,\mathsf{U}_0,Z_0,\ldots,Z_t)
\end{equation}
for tests invariant under common multiplication of all field variables by $\omega\in\mathbb{S}_{\mathbb{F}}$, leaving $I$ unchanged. For polynomial $f$, we allow all continuous tests of polynomial growth with this invariance. For Lipschitz $f$, we require continuous tests of at most quadratic growth.
Note the distinction between the two sequences. Each new $\mathsf{U}_{j+1}$ is a function of the same mark and the preceding Gaussian field. The $Z_j$ are jointly Gaussian, but their correlations are computed from the $\mathsf{U}_j$. These correlations link successive steps of the iteration.

\subsection{Projection Statistics for a Finite Iteration}\label{app:stats}
Repeated multiplication by $\bm W$ produces sums in which several factors share indices. We use graphs to keep track of these indices.
\subsubsection{An example with two factors}
Form the diagonal matrix $\bm J=\operatorname{diag}(I_0,\ldots,I_{N-1})$. In a normalized trace with two copies of $\bm W$, the two labels can coincide or differ. In the former case, there is only one Bernoulli factor after taking the expectation, since $I_i^2=I_i$. Thus
\begin{align*}
 \frac1N\mathbb{E}\operatorname{tr}(\bm J\bm W\bm J\bm W)
 &=\frac{p^2}{N}\operatorname{tr}\bm W^2+
   \frac{p-p^2}{N}\sum_i |W_{ii}|^2\\
 &=p^2+O(\delta_N^2).
\end{align*}
This calculation separates two issues. Coincident labels determine the moments of the marks, while summing over the labels uses the projection identity. In the graph representation, each summation index corresponds to a vertex and each factor $W_{ij}$ to a directed edge.

\subsubsection{Balanced graphs}
Let $\mathcal G=(\mathcal V,\mathcal A)$ be a connected directed graph with vertices $\mathcal V$ and edges $\mathcal A$, allowing repeated edges and loops. At vertex $v$, the out-degree $\deg_{\rm out}(v)$ counts edges leaving $v$ and the in-degree $\deg_{\rm in}(v)$ counts edges entering $v$. We count repeated edges separately and each loop once in each degree.

We call the graph balanced if every vertex $v$ satisfies
\[
\begin{cases}
 \deg_{\rm out}(v)=\deg_{\rm in}(v), & \mathbb F=\mathbb C,\\
 \deg_{\rm out}(v)+\deg_{\rm in}(v)\text{ is even}, & \mathbb F=\mathbb R.
\end{cases}
\]
A labeling $i:\mathcal V\to\mathcal I_N$ assigns a coordinate $i(v)$ to each vertex $v$. An edge $(v,w)$ uses $i(v)$ as a row index and $i(w)$ as a column index. Define
\[
 T(\mathcal{G})=N^{-1}\sum_{i:\mathcal V\to\mathcal{I}_N}
 \prod_{(v,w)\in\mathcal A}W_{i(v),i(w)} .
\]
For $T_{\rm inj}(\mathcal G)$ we sum only over injective labelings, which give distinct vertices distinct coordinates. For each fixed balanced graph, we show that both sums have limits depending only on the graph and $e$.
More precisely, all errors below are uniform for fixed $e_N$ and a common upper bound $\delta_N$ in~\eqref{eq:quadratic}. We first allow repeated labels. This permits matrix multiplication at a vertex of degree two.
A two-edge path illustrates the reduction. Summing its middle label gives
\[
 \sum_j W_{ij}W_{jk}=\mathbf{1}_{\{i=k\}}+\nu_N W_{ik}.
\]
The indicator $\mathbf 1_{\{i=k\}}$ identifies the endpoints, and $\nu_N W_{ik}$ replaces the path by a single edge. To handle loops and repeated eliminations, we assign each edge a matrix $\bm M$ and each vertex a diagonal weight $\bm D$ of the form
\[
 \bm M=a\bm I_N+b\bm W+\bm E,\quad
 \bm D=c\bm I_N+\bm E',
\]
where $\|\bm E\|_{\mathrm{op}}+\|\bm E'\|_{\mathrm{op}}=O(\delta_N)$. The weight at a vertex labeled $i$ is $D_{ii}$. All scalar coefficients are bounded and have limits. Initially $a=0$, $b=c=1$, and the errors vanish. A loop can be multiplied into its vertex weight since $\max_i|W_{ii}|\le\delta_N$. Products retain these forms because terms containing an error have operator norm $O(\delta_N)$ and
\[
\ifCLASSOPTIONtwocolumn
\begin{aligned}
 &(a\bm I_N+b\bm W)(a'\bm I_N+b'\bm W)\\
 &\quad=(aa'+bb')\bm I_N+(ab'+ba'+\nu_Nbb')\bm W .
\end{aligned}
\else
 (a\bm I_N+b\bm W)(a'\bm I_N+b'\bm W)
 =(aa'+bb')\bm I_N+(ab'+ba'+\nu_Nbb')\bm W .
\fi
\]

\subsubsection{Eliminating vertices}
Induct on the number of vertices for the unrestricted sum. After absorbing loops, a single vertex gives $c+O(\delta_N)$. At a degree-two vertex, the edges have consistent orientations in the complex case. In the real case, we can transpose edge matrices as needed. Eliminating the vertex replaces the two edge matrices $\bm M_1,\bm M_2$ by $\bm M_1\bm D_v\bm M_2$, where $\bm D_v$ is its weight matrix. A loop may result. Connectivity and the degree conditions are preserved.

Suppose at least two vertices remain and none has degree two. With loops removed, all degrees are at least four. Expand each edge as $a\bm I_N$ plus its remainder. In any term with an identity edge, contract that edge, multiply the endpoint weights and apply induction. In the one term with no identity edges, each edge matrix has row and column $\ell_4$ norms at most $C\delta_N$, since each row and column of the error has Euclidean norm $O(\delta_N)$.
Contraction preserves the degree condition because it removes one incoming and one outgoing incidence at the merged vertex, or two incidences in the real case.

\subsubsection{Using the \texorpdfstring{$\ell_4$}{l4} norm bound}
Entrywise bounds alone are too expensive here. For instance, a graph with $v$ vertices all of degree four has $2v$ edges. Estimating each factor by $C N^{-1/4}$ and counting labelings would give only $O(N^{v/2-1})$. Instead, sum a whole row or column at a time.

We take absolute values and absorb the bounded vertex weights. Sum the labels in any fixed order. At a vertex of original degree $a\ge4$ in the remaining loop-free graph, let $b$ of its incident edges still be present when its label is summed out. With all other labels fixed, these edges give $b$ row or column factors $f_h$. Supply $a-b$ factors of one and apply H{\"o}lder's inequality with all exponents $a$:
\[
\ifCLASSOPTIONtwocolumn
\begin{aligned}
 \sum_{l=0}^{N-1}\prod_{h=0}^{b-1}|f_h(l)|
 &\le N^{(a-b)/a}\prod_{h=0}^{b-1}\|f_h\|_a\\
 &\le N^{(a-b)/4}(C\delta_N)^b\\
 &\le C_{\mathcal{G}}N^{(a-2b)/4}.
\end{aligned}
\else
 \sum_{l=0}^{N-1}\prod_{h=0}^{b-1}|f_h(l)|
 \le N^{(a-b)/a}\prod_{h=0}^{b-1}\|f_h\|_a
 \le N^{(a-b)/4}(C\delta_N)^b
 \le C_{\mathcal{G}}N^{(a-2b)/4}.
\fi
\]
Here $\|f_h\|_a\le\|f_h\|_4\le C\delta_N$, even for a remainder matrix, since the row and column Euclidean norms of the error are $O(\delta_N)$. Writing $a_v,b_v$ for the two counts at vertex $v$, we see that each edge contributes twice to the sum of the original degrees and once to the sum of the numbers $b$. Hence
\[
 \sum_v(a_v-2b_v)=2|\mathcal A|-2|\mathcal A|=0 .
\]
All powers cancel before the normalization by $N$. Therefore, the term with no identity edges is $O(N^{-1})$. This completes the induction for $T$.

For $T_{\rm inj}$, we insert the product of $1-\mathbf{1}_{\{i(v)=i(w)\}}$ over unordered pairs of distinct vertices. Expanding the product gives a finite linear combination of unrestricted sums on graphs obtained by identifying vertices. They are still connected and balanced. Thus the injective sum has the same universality property, though its limit need not equal that of $T$.

\subsection{From a Polynomial Iteration to Balanced Graphs}\label{app:graphs}
This subsection turns the finite iteration into a finite sum of graph expressions. Each graph records the matrix entries introduced by successive multiplications by $\bm W$. Rotational symmetry leaves only balanced graphs, whose limiting averages we studied above.

Suppose $f,\psi$ are polynomials in real coordinates. In the complex case, write them in variables and conjugates. Assign charge $1$ to each unconjugated field variable, $-1$ to its conjugate, and zero to the support indicator $I$. Equivariance of $f$ means that each monomial in the update has total charge one, while invariance of $\psi$ means that its monomials have charge zero. Averaging over common rotations removes every monomial with a different charge. Over $\mathbb R$, we read charges modulo two. Thus, the total degree in the sign-changing variables is odd for an update monomial and even for a test monomial. Since the number of steps and the polynomial degrees are fixed, recursively expanding~\eqref{eq:it} produces only finitely many terms.

\subsubsection{One copy of the statistic}
The first substitution in a monomial is
\begin{equation}\label{eq:graph-substitution}
\ifCLASSOPTIONtwocolumn
\begin{gathered}
 z_i^j=\sum_{\ell=0}^{N-1}W_{i\ell}u_\ell^j,\\
 \overline{z_i^j}=\sum_{\ell=0}^{N-1}W_{\ell i}\overline{u_\ell^j}.
\end{gathered}
\else
 z_i^j=\sum_{\ell=0}^{N-1}W_{i\ell}u_\ell^j,\quad
 \overline{z_i^j}=\sum_{\ell=0}^{N-1}W_{\ell i}\overline{u_\ell^j}.
\fi
\end{equation}
The second identity uses $\bm W^*=\bm W$. For example, expanding the invariant test $|z_i^0|^2$ gives
\begin{equation}\label{eq:two-edge-example}
\begin{aligned}
 |z_i^0|^2&=\sum_{\ell,m=0}^{N-1}W_{i\ell}W_{mi}u_\ell^0\overline{u_m^0},\\
 \mathbb{E}|z_i^0|^2&=\sum_{\ell=0}^{N-1}|W_{i\ell}|^2.
\end{aligned}
\end{equation}
The two matrix factors are directed edges from the root $i$ to $\ell$ and from $m$ to the root. Independence and centering leave only $\ell=m$ in the expectation. Then, averaging over $i$ gives $N^{-1}\operatorname{tr}(\bm W^2)=1$, in agreement with the variance of the scalar Gaussian limit.

Each substitution introduces a new summation index and joins it to the current vertex by one edge. Since each new vertex connects to exactly one earlier vertex, the resulting graph is a directed tree $\mathcal{G}=(\mathcal{V},\mathcal{A})$ rooted at the coordinate of the test. The vertices represent formal indices, not their numerical values. After the recursion reaches $\bm u^0$, a typical term has the form
\begin{equation}\label{eq:tree-term}
\ifCLASSOPTIONtwocolumn
\begin{aligned}
 &\frac1N\sum_{i:\mathcal{V}\to\mathcal{I}_N}
   \prod_{(v,w)\in\mathcal{A}}W_{i(v),i(w)}\\
 &\quad\times\prod_{v\in\mathcal{V}}\varphi_v(Y_{i(v)},u^0_{i(v)}),
\end{aligned}
\else
 \frac1N\sum_{i:\mathcal{V}\to\mathcal{I}_N}
 \prod_{(v,w)\in\mathcal{A}}W_{i(v),i(w)}
 \prod_{v\in\mathcal{V}}\varphi_v(Y_{i(v)},u^0_{i(v)}),
\fi
\end{equation}
where $\varphi_v$ is the monomial left at $v$ in the mark and the initialization.

Group vertices with equal labels into blocks. This gives a partition $\pi$ of $\mathcal V$. Write $\Pi(\mathcal V)$ for the set of all partitions, $\mathcal V/\pi$ for the set of blocks of $\pi$, and $q_\pi(v)$ for the block containing $v$. Assigning a distinct coordinate to each block gives an injective map $\iota:\mathcal V/\pi\hookrightarrow\mathcal I_N$. The symbol $\circ$ denotes composition, i.e., $(\iota\circ q_\pi)(v)=\iota(q_\pi(v))$. Thus, every labeling $i$ determines a unique pair $(\pi,\iota)$ with $i=\iota\circ q_\pi$. For the summand $g(i)$ in~\eqref{eq:tree-term}, we obtain
\begin{equation}\label{eq:partition-labels}
\ifCLASSOPTIONtwocolumn
\begin{aligned}
 \sum_{i:\mathcal{V}\to\mathcal{I}_N}g(i)
 &=\sum_{\pi\in\Pi(\mathcal{V})}
   \sum_{\iota:\mathcal{V}/\pi\hookrightarrow\mathcal{I}_N}
   g(\iota\circ q_\pi).
\end{aligned}
\else
 \sum_{i:\mathcal{V}\to\mathcal{I}_N}g(i)
 =\sum_{\pi\in\Pi(\mathcal{V})}
   \sum_{\iota:\mathcal{V}/\pi\hookrightarrow\mathcal{I}_N}
   g(\iota\circ q_\pi).
\fi
\end{equation}
Because the pairs $(Y_i,u_i^0)$ are independent and identically distributed across coordinates, the expected product of the vertex factors for $\pi$ is
\[
 \prod_{B\in\pi}\mathbb{E}\left[\prod_{v\in B}\varphi_v(Y,\mathsf U_0)\right].
\]
Write $\operatorname{ch}(v)$ for the charge of $\varphi_v$. Each factor $W_{i\ell}u_\ell^j$ transfers one unit of charge from $i$ to $\ell$, and conjugation reverses the edge. Since the test at the root has charge zero, the local balance at each vertex is
\[
 \operatorname{ch}(v)+\deg_{\rm out}(v)-\deg_{\rm in}(v)=0.
\]
Over $\mathbb R$, the charge balance holds modulo two. By symmetry, a block contributes zero in expectation unless the sum of its charges vanishes. Merging the vertices of each block gives the quotient graph. Edges within a block contribute once to each degree and cancel in the difference. Therefore, summing the charge balance over each block forces equal in- and out-degrees at every quotient vertex over $\mathbb{C}$ and even total degree over $\mathbb{R}$. Hence only balanced quotient graphs survive. For each fixed partition, the remaining matrix sum is an injective balanced graph sum $T_{\rm inj}$, multiplied by a scalar mark moment. The number of partitions is finite, so the expectation of the empirical statistic is a finite linear combination of the graph sums already controlled above.

\subsubsection{Two copies}
To show convergence in probability, we also expand the squared modulus of the empirical average. This introduces two rooted trees and normalization $N^{-2}$. If their labelings share a coordinate, identifying equal labels joins the two trees into one connected balanced quotient graph. Its graph sum is $O(1)$ under the normalization $N^{-1}$, so this contribution to the second moment is $O(N^{-1})$.

If the two trees have disjoint labels, independence makes their mark moments factor. The only difference from the product of the two first moments is the exclusion of cross-tree coincidences. Inclusion--exclusion expresses that difference as a finite sum of terms in which at least one pair of vertices is identified. Each such identification gives a connected balanced quotient graph and again contributes $O(N^{-1})$. Therefore, the variance tends to zero.

\subsubsection{A reference projection}
To compute the common limit of the polynomial statistics, we take $\bm P$ to be an independent Haar projection onto a uniformly distributed subspace of dimension $e_N N$ in $\mathbb F^N$. Rotational invariance lets us describe what remains random after each multiplication. For a unit vector $\bm v$, $\|\bm P\bm v\|_2^2$ has the distribution of $\sum_{i=0}^{e_N N-1}|G_i|^2/\sum_{i=0}^{N-1}|G_i|^2$ for independent standard Gaussians $G_i$~\cite{haar}. For $m$ terms, $\beta\sum_{i=0}^{m-1}|G_i|^2$ is chi-squared with $\beta m$ degrees of freedom. For $0<x<1$, applying Chernoff's inequality to its moment generating function $(1-2t)^{-\beta m/2}$ gives
\begin{equation}\label{eq:chi}
 \mathbb{P}\left\{\left|m^{-1}\sum_{i=0}^{m-1}|G_i|^2-1\right|>x\right\}\le2\exp(-cmx^2).
\end{equation}

At $x=C\sqrt{\log N/N}$, a union bound on all coordinate vectors gives the needed diagonal estimate. The spherical argument in Appendix~\ref{app:haar} now bounds $L_4(\bm W)$ by $C'N^{-1/4}$ with high probability. Enlarge $\delta_N$ to include this bound. Conditional on any such projection the preceding estimates are uniform, so it remains to identify the limit for this reference model.

\subsection{Repeated Use of a Haar Projection}\label{app:regression}
If each multiplication involved a new projection, a single spherical calculation would suffice. Here part of the next answer is already determined. We first compute how much of the next scalar field is predicted by the preceding ones. Then, we identify precisely the same coefficients in the vector iteration.

\subsubsection{Gaussian regression}
Let $\bm C_t=(\mathbb{E}\overline{\mathsf{U}_i}\mathsf{U}_j)_{0\le i,j<t}$ and $\bm b_t=(\mathbb{E}\overline{\mathsf{U}_j}\mathsf{U}_t)_{0\le j<t}$, the latter a column vector. Since $Y$ is independent of the Gaussian fields, regression on $Z_{l-1}$ and~\eqref{eq:orth} give, for $l\ge1$,
\begin{equation}\label{eq:hist}
 \mathbb{E}\bar Z_j\mathsf{U}_l=(\mathbb{E}\bar Z_j Z_{l-1})\mathbb{E}[\bar Z_{l-1} f(Y,Z_{l-1})]=0 .
\end{equation}
For $l=0$, independence gives $\mathbb E[\bar Z_j\mathsf U_0]=0$. We claim that $\bm C_t$ is positive definite for every $t\ge1$. This holds for $\bm C_1=(1)$. Given the claim for $t$, the conditional law of $Z_{t-1}$ given $Z_0,\ldots,Z_{t-2},Y,\mathsf{U}_0$ has a positive density everywhere. By~\eqref{eq:orth}, for a set of marks of positive probability the continuous function $f(Y,\cdot)$ is nonconstant. On this set, $\mathsf{U}_t$ has positive conditional variance, whereas $\mathsf{U}_0,\ldots,\mathsf{U}_{t-1}$ are known. Thus $\mathsf{U}_t$ is not in their linear span in $L^2$, the space of random variables with finite norm $\|X\|_{L^2}=(\mathbb E|X|^2)^{1/2}$. This proves the claim for $t+1$.

By~\eqref{eq:rec}, the regression of $Z_t$ on $Z_0,\ldots,Z_{t-1}$ has the same Gram matrix. Orthogonality of the regression error to the predictors means that $\bm C_t\bm a_t=\bm b_t$. Its variance is the Schur complement in $\bm C_{t+1}$. Thus
\begin{equation}\label{eq:reg}
 \begin{gathered}
 Z_t=\sum_{j<t}a_{t,j}Z_j+\sigma_t G_t,\\
 \bm a_t=\bm C_t^{-1}\bm b_t,\quad
 \sigma_t^2=1-\bm b_t^*\bm C_t^{-1}\bm b_t>0 ,
 \end{gathered}
\end{equation}
where $G_t$ is a fresh independent standard Gaussian. At $t=0$, the sum is empty and $\sigma_0=1$. The convention $\mathbb{E}\bar Z_iZ_j$ in~\eqref{eq:rec} gives the coefficients in~\eqref{eq:reg} without conjugation.

\subsubsection{What one answer reveals about a projection}
Let $\bm P'$ be a Haar projection of rank $m$ in dimension $D$, with $0<m<D$. For a known $\bm v\ne0$, set $\ell=\|\bm P'\bm v\|_2^2/\|\bm v\|_2^2$. The Gaussian ratio above gives $0<\ell<1$ almost surely. Since $\langle \bm v, \bm P'\bm v\rangle=\|\bm P'\bm v\|_2^2$, we have
\begin{equation}\label{eq:query}
 \bm P'\bm v=\ell\bm v+\sqrt{\ell(1-\ell)}\,\|\bm v\|_2\bm u ,
 \quad \bm u\perp\bm v,\quad \|\bm u\|_2=1 .
\end{equation}
Conditional on $\ell$, $\bm u$ is uniform on the unit sphere in $\bm v^\perp$, the orthogonal complement of $\operatorname{span}\{\bm v\}$. The answer determines the projection on $\operatorname{span}\{\bm v,\bm u\}$ because the two nonzero orthogonal vectors $\bm P'\bm v$ and $\bm v-\bm P'\bm v$ belong to the range and null space, respectively. Conditional on the answer, the remaining projection is Haar of rank $m-1$ on the orthogonal complement of this plane.
Indeed, in the ordered basis $\bm v/\|\bm v\|_2,\bm u$ the observed block is exactly
\[
 \begin{pmatrix}\ell&\sqrt{\ell(1-\ell)}\\
 \sqrt{\ell(1-\ell)}&1-\ell\end{pmatrix}.
\]
The first column is the answer divided by $\|\bm v\|_2$, and self-adjointness and idempotence determine the other column. This block has rank one, and the plane and its orthogonal complement are invariant.

To see the conditional assertion, consider the orthogonal or unitary group fixing $\bm v$. Projections with the same $\ell$ form one orbit under conjugation. To map one projection to another, first match the directions $\bm u$ and then the remaining ranges. Averaging a continuous test of $\bm P'$ over this group gives a function of $\ell$ alone. Multiplying by any bounded function of $\ell$ and taking expectations gives the same integral as for the original test, by invariance. Thus the average is the conditional expectation. Drawing $\bm u$ uniformly and then the remaining projection uniformly gives exactly this invariant orbit law. The argument can be repeated after conditioning on the external inputs and past answers, since the next input is then known.

\subsection{Coupling the Observed Fields With Gaussian Copies}\label{app:coupling}
For polynomial $f$, we use the same marks and initialization as in~\eqref{eq:it}. At step $t$, draw a fresh standard Gaussian vector $\bm g^t$. Use its coordinates for $G_t$ in~\eqref{eq:reg} to construct independent copies of~\eqref{eq:rec} across coordinates, denoted by $\widetilde{\bm z}^t,\widetilde{\bm u}^t$. We will generate the Haar answers using these same Gaussian vectors so that for each fixed $t$ and $1\le b<\infty$,
\begin{equation}\label{eq:couple}
 \|\bm u^t-\widetilde{\bm u}^t\|_{[b]}+\|\bm z^t-\widetilde{\bm z}^t\|_{[b]}\xrightarrow{\mathbb{P}}0 .
\end{equation}
The initial inputs coincide. Assuming~\eqref{eq:couple} at earlier steps, the assertion for $\bm u^t$ follows from the polynomial update. Indeed, the difference of the values of a polynomial of degree $l\ge1$ at $x,y$ is bounded in modulus by $C(1+\|x\|_2+\|y\|_2)^{l-1}\|x-y\|_2$. Apply H{\"o}lder's inequality with the empirical $2b$ norms of the two factors. All moments of fixed order of the scalar copies are finite.

\subsubsection{The subspace already observed}
For the output, condition on the inputs external to the projection and on the history through step $t-1$, including the auxiliary variables generated so far. Put
\[
 \bm B_t=[\,\bm u^0\ \cdots\ \bm u^{t-1}\ \bm z^0\ \cdots\ \bm z^{t-1}\,],\quad
 \mathcal{L}_t=\operatorname{ran}\bm B_t .
\]
The subspace $\mathcal L_t$ is spanned by $\bm P\bm u^j,(\bm I_N-\bm P)\bm u^j$ for $j<t$. The action of $\bm P$ on $\mathcal{L}_t$ is known. On $\mathcal{L}_t^\perp$, its conditional law is Haar. By induction, the law of large numbers for the copies, and~\eqref{eq:hist},
\[
\ifCLASSOPTIONtwocolumn
\begin{gathered}
 N^{-1}\bm B_t^*\bm B_t\xrightarrow{\mathbb{P}}\begin{pmatrix}\bm C_t&0\\0&\bm C_t\end{pmatrix},\\
 N^{-1}\bm B_t^*\bm u^t\xrightarrow{\mathbb{P}}\binom{\bm b_t}{0},\quad
 N^{-1}\|\bm u^t\|_2^2\xrightarrow{\mathbb{P}}1 .
\end{gathered}
\else
 N^{-1}\bm B_t^*\bm B_t\xrightarrow{\mathbb{P}}\begin{pmatrix}\bm C_t&0\\0&\bm C_t\end{pmatrix},
 \quad N^{-1}\bm B_t^*\bm u^t\xrightarrow{\mathbb{P}}\binom{\bm b_t}{0},\quad
 N^{-1}\|\bm u^t\|_2^2\xrightarrow{\mathbb{P}}1 .
\fi
\]
For example, an entry of the upper right block is $N^{-1}\langle \bm u^i, \bm z^j\rangle$. Replacing each vector by its scalar copies costs $o_{\mathbb{P}}(1)$ by the Cauchy--Schwarz inequality and~\eqref{eq:couple}. The resulting empirical average tends to $\mathbb{E}\overline{\mathsf{U}_i}Z_j=0$ by~\eqref{eq:hist}. This zero block is why the component along past outputs will disappear.

With high probability, the first matrix is invertible. Projecting the current input onto $\mathcal{L}_t$ gives
\[
 \bm u^t=\sum_{j<t}\alpha_j\bm u^j+\sum_{j<t}\delta_j\bm z^j+\bm v,\quad \bm v\perp\mathcal{L}_t .
\]
The coefficients and residual solve
\[
 \begin{aligned}
 \binom{\bm\alpha}{\bm\delta}
 &=(N^{-1}\bm B_t^*\bm B_t)^{-1}(N^{-1}\bm B_t^*\bm u^t),\\
 N^{-1}\|\bm v\|_2^2
 &=N^{-1}\|\bm u^t\|_2^2
   -(N^{-1}\bm B_t^*\bm u^t)^*\binom{\bm\alpha}{\bm\delta}.
 \end{aligned}
\]
Consequently, $(\bm\alpha,\bm\delta)\xrightarrow{\mathbb{P}}(\bm a_t,\bm0)$ and $\|\bm v\|_2^2/N\xrightarrow{\mathbb{P}}\sigma_t^2$. At $t=0$, we simply take $\bm v=\bm u^0$. Applying $\bm W$ and using~\eqref{eq:quadratic} gives
\begin{equation}\label{eq:query1}
 \bm z^t=\sum_{j<t}\alpha_j\bm z^j+\sum_{j<t}\delta_j(\bm u^j+\nu_N\bm z^j)+\bm W\bm v .
\end{equation}

\subsubsection{The new Gaussian contribution}
Only $\bm W\bm v$ in~\eqref{eq:query1} requires a new multiplication. The unobserved space has dimension $N-O(t)$ and the remaining rank is $e_N N-O(t)$. Draw $\ell$ from its conditional ratio law, independently of $\bm g^t$. By~\eqref{eq:chi}, $\ell\xrightarrow{\mathbb{P}} e$. Let $\bm g_\perp^t$ be the projection of $\bm g^t$ onto $(\mathcal{L}_t+\operatorname{span}\{\bm v\})^\perp$. Its normalized direction is uniform there. Thus~\eqref{eq:query} gives the coupling
\[
 \bm W\bm v=\frac{\ell-e_N}{\sqrt{e_Nq_N}}\bm v+
 \sqrt{\frac{\ell(1-\ell)}{e_Nq_N}}\,\frac{\|\bm v\|_2}{\|\bm g_\perp^t\|_2}\bm g_\perp^t .
\]
The coefficient of $\bm v$ tends to zero. In the coefficient of $\bm g_\perp^t$, the square root tends to one and $\|\bm v\|_2/\sqrt N\xrightarrow{\mathbb{P}}\sigma_t$. To recover the fresh vector used in~\eqref{eq:reg}, we must still undo the projection of $\bm g^t$. Conditionally on the history, the discarded space has dimension at most $2t+1$, so
\[
 \mathbb{E}[\|\bm g^t-\bm g_\perp^t\|_2^2\mid\text{history}]\le2t+1,
 \quad \|\bm g_\perp^t\|_2/\sqrt N\xrightarrow{\mathbb{P}}1 .
\]
For $b\ge2$, use $\|\bm w\|_{[b]}\le N^{-1/b}\|\bm w\|_2$. For $b<2$, use $\|\bm w\|_{[b]}\le\lVert \bm w\rVert_{[2]}$. Thus the correction vanishes in every fixed empirical norm. The decomposition of the current input also bounds $\|\bm v\|_{[b]}$ in probability. We obtain
\[
 \|\bm W\bm v-\sigma_t\bm g^t\|_{[b]}\xrightarrow{\mathbb{P}}0 .
\]
In~\eqref{eq:query1} the coefficients of the old inputs now vanish and those of the old outputs converge to the coefficients in~\eqref{eq:reg}. This is precisely the induction step in~\eqref{eq:couple}.

At each step, we leave the remaining projection to be drawn from its conditional Haar law. Thus unused components of past auxiliary Gaussians reveal no additional information about that projection. On the exceptional events of rank deficiency or $\bm v=0$, we use the exact conditional law. These events have vanishing probability. This construction preserves the joint law of the iterates.

For a polynomial test, the coupling and the law of large numbers now give~\eqref{eq:joint} for the Haar projection. By polynomial comparison, the same statistic also converges in probability to the deterministic graph limit. Uniqueness of the limit identifies that limit with the right side of~\eqref{eq:joint}, proving the formula for both deterministic projections.

\subsection{Removing the Polynomial Restrictions}\label{app:lipschitz}
We first extend the class of tests. Then, we approximate the update while preserving its moment conditions.
\subsubsection{Continuous tests of a polynomial iteration}
For polynomial $f$, we average the empirical law of $(Y_i,u_i^0,z_i^0,\ldots,z_i^t)$ over common rotations by $\omega\in\mathbb{S}_{\mathbb{F}}$. The rotation average of each real-coordinate monomial is an invariant polynomial, and the target law in~\eqref{eq:joint} is already invariant. Thus every moment of the averaged measure converges in probability to the corresponding target moment.

From any subsequence, extract a further subsequence along which all the countably many moments converge almost surely. The second moments give tightness, and the higher even moments allow passage of each moment to any weak limit by truncation. The target vector consists only of bounded marks and Gaussian variables. It excludes the polynomial outputs $\mathsf{U}_j$ for $j\ge1$. Its moment generating function is finite near zero, so its moments determine the law. A further truncation proves convergence for continuous tests of polynomial growth. For invariant tests, the rotation average does not affect the integral. The subsequence criterion proves~\eqref{eq:joint} in probability. Throughout, continuity on each of the two slices $I=0,1$ suffices.

\subsubsection{Approximating the update without changing its normalization}
For $f$ in Lemma~\ref{le:match}, we use the mean-square norm $\|g\|_{L^2}=(\mathbb{E}|g(Y,Z)|^2)^{1/2}$. Real-coordinate polynomials approximate $f$ in this norm by compactness of the support of $Y$, the Gaussian Hermite expansion~\cite{janson}, and independence. The equivariant average $P(x)\mapsto\mathbb{E}_\omega[\bar\omega P(\omega\cdot x)]$, with $x=(I,\xi,z)$, $\omega\cdot x=(I,\omega\xi,\omega z)$ and $\omega$ uniform on $\mathbb{S}_{\mathbb{F}}$, does not increase the error by Jensen's inequality and invariance. For the resulting polynomials $P_l$, we set
\[
 Q_l(Y,Z)=P_l(Y,Z)-Z\mathbb{E}[\bar Z P_l(Y,Z)],\quad f_l=Q_l/\|Q_l\|_{L^2}.
\]
By~\eqref{eq:orth}, the denominator tends to one and $\|f_l-f\|_{L^2}\to0$. The first two conditions in~\eqref{eq:orth} hold exactly. Since functions of $Y$ alone form a closed subspace of $L^2$, the last condition holds for all sufficiently large $l$.

\subsubsection{Stability at a fixed time}
Run the two updates with the same projection, marks, and initialization. Write $\bm z_f^j$ and $\bm z_{f_l}^j$ for their respective fields at step $j$. Let $\operatorname{Lip}_z(f)$ denote the Lipschitz constant in $z$, uniform over $Y$. For $d_j=\lVert \bm z_f^j-\bm z_{f_l}^j\rVert_{[2]}$, $d_0=0$ and
\[
 d_{j+1}\le\|\bm W\|_{\mathrm{op}}\big[\operatorname{Lip}_z(f)d_j+
 \lVert (f-f_l)(\bm Y,\bm z_{f_l}^j)\rVert_{[2]}\big] .
\]
We have used the Lipschitz property only for $f$. The mean-square error $\lVert (f-f_l)(\bm Y,\bm z_{f_l}^j)\rVert_{[2]}^2$ is an empirical average of a continuous invariant test of polynomial growth. Thus, for fixed $l,j$, the root mean square error converges in probability to $\|f_l-f\|_{L^2}$. Iterating at fixed $t$ gives, for every $v>0$,
\begin{equation}\label{eq:stable}
 \lim_{l\to\infty}\limsup_{N\to\infty}
 \mathbb{P}\{\max_{j\le t}d_j>v\}=0 .
\end{equation}
The constants in the proof of~\eqref{eq:stable} may grow with $t$ but need not involve any derivative of $f_l$. Indeed, the comparison first replaces the input of $f$, and only then replaces $f$ by $f_l$ at a point of the polynomial iteration.

The scalar covariance matrices also converge. In a cross moment of two updates in~\eqref{eq:rec}, replacing both occurrences of $f_l$ by $f$ at the same fields costs at most $2\|f_l-f\|_{L^2}$ by the Cauchy--Schwarz inequality and the unit second moments. If the preceding covariances converge, use the positive square roots of their real covariance matrices and a common standard normal vector to couple the two Gaussian histories in mean square. Then, continuity of matrix square roots and the Lipschitz property of $f$ give convergence of the new cross moment. This proves the assertion by induction, since the cross moments with $\mathsf{U}_0$ vanish.

For invariant tests satisfying $|\psi(x)-\psi(y)|\le C(1+\|x\|_2+\|y\|_2)\|x-y\|_2$, the Cauchy--Schwarz inequality and~\eqref{eq:stable} control the empirical difference. The scalar difference is controlled by the same argument. Hence~\eqref{eq:joint} holds for these tests. This includes the rotation averages of bounded Lipschitz tests and the squared norm. Consequently, the rotation-averaged measures converge weakly in probability and their second moments converge. To handle continuous tests of at most quadratic growth, we note that for any cutoff $L>0$,
\[
 \|x\|_2^2\mathbf{1}_{\{\|x\|_2^2>2L\}}\le 2[\|x\|_2^2-\min(\|x\|_2^2,L)] .
\]
The integral of the right side vanishes as $N\to\infty$ followed by $L\to\infty$. Truncation gives~\eqref{eq:joint} and, in particular,~\eqref{eq:emp}.

\subsection{Approximation in a Fixed Number of Steps}\label{app:steps}
The remaining term in~\eqref{eq:diff} is the difference between successive fields. Its limiting squared norm is determined by their correlation. For $f=\sqrt{q/e}\,(V-Z)$, integration by parts and~\eqref{eq:norm} give
\begin{equation}\label{eq:kappa}
\ifCLASSOPTIONtwocolumn
\begin{aligned}
 0\le\kappa&:=\beta^{-1}\mathbb{E}\|\nabla_z f\|_{\rm F}^2\\
 &=\frac qe\left(J_V-2\operatorname{Re}\mathbb{E}\bar Z V+1\right)\\
 &=\frac qe(J_V-1)<1 .
\end{aligned}
\else
 0\le\kappa:=\beta^{-1}\mathbb{E}\|\nabla_z f\|_{\rm F}^2
 =\frac qe\left(J_V-2\operatorname{Re}\mathbb{E}\bar Z V+1\right)=\frac qe(J_V-1)<1 .
\fi
\end{equation}
We use a Hermite expansion to show that the limiting mean-square difference between successive iterates decays geometrically. Let $Z'=cZ+\sqrt{1-c^2}\,G$ with $0\le c\le1$, where $G$ is a standard Gaussian independent of $(Y,Z)$. Conditional on $Y$, expand $f(Y,Z)$ in the orthonormal multivariate Hermite basis for the standard real Gaussian vector $\sqrt\beta Z$. Let $w_l$ be the sum of squared moduli of the coefficients of total degree $l$, averaged over $Y$. Then
\begin{equation}\label{eq:herm}
 \begin{gathered}
 K(c)=\mathbb{E}\overline{f(Y,Z)}f(Y,Z')=\sum_{l\ge0}w_l c^l,\\
 \sum_l w_l=1,\quad \sum_l l w_l=\kappa .
 \end{gathered}
\end{equation}
For the first equality, if $h_\alpha$ is a normalized Hermite polynomial with multi-index $\alpha=(\alpha_0,\ldots,\alpha_{\beta-1})$ and total degree $|\alpha|=\sum_j\alpha_j$, then $\mathbb{E}[h_\alpha(\sqrt\beta Z')\mid Z]=c^{|\alpha|}h_\alpha(\sqrt\beta Z)$, using real coordinates. This follows by conditioning the generating function $\exp(\langle t, x\rangle-\|t\|_2^2/2)$, which replaces $t$ by $ct$. Orthogonality now leaves the squared coefficient at each index. The second equality is Parseval's identity.

For the last equality, differentiation in coordinate $j$ lowers the index by one with coefficient $\sqrt{\alpha_j}$. For Lipschitz functions, the same coefficient identity follows by Gaussian integration by parts for weak derivatives. Apply Parseval to these derivatives and sum over $j$. Differentiating in $\sqrt\beta Z$ accounts for the factor $1/\beta$ in~\eqref{eq:kappa}. Complex outputs use the same real basis with complex coefficients~\cite{janson}.

Since $1-c^l\le l(1-c)$, $K$ maps $[0,1]$ into itself and $1-K(c)\le\kappa(1-c)$. Put $c_j=\mathbb{E}\bar Z_j Z_{j+1}$. Independence and centering of $\mathsf{U}_0$ give $c_0=0$. If $c_j\in[0,1]$, then $(Z_j,Z_{j+1})$ has the law of $(Z,Z')$ at $c=c_j$. By~\eqref{eq:rec} and the use of the same mark at both steps, $c_{j+1}=K(c_j)$. Hence
\[
 \lVert \bm z^{t+1}-\bm z^t\rVert_{[2]}^2\xrightarrow{\mathbb{P}}\mathbb{E}|Z_{t+1}-Z_t|^2=2(1-c_t)\le2\kappa^t ,
\]
where the convergence follows from~\eqref{eq:joint}. Choose $t$ so that $2\kappa^t<\eta^2/4$. For this fixed $t$,~\eqref{eq:joint} also gives $\lVert \bm u^{t+1}\rVert_{[2]}\xrightarrow{\mathbb{P}}1$. Hence the normalization error in~\eqref{eq:diff} is bounded in root mean square by $O(|e_N-e|)\lVert \bm u^{t+1}\rVert_{[2]}=o_{\mathbb{P}}(1)$. With high probability, both terms are smaller than $\eta/2$. This proves~\eqref{eq:match} and completes the proof of Lemma~\ref{le:match}.\hfill\IEEEQED

\section{Computation of the Threshold}\label{app:gauss}
Recall that $H_j(a)=\mathbb{E}(|Z|-a)_+^j$ for $j=1,2$. At the minimizing scale $a$, \eqref{eq:stat} gives
\[
\ifCLASSOPTIONtwocolumn
\begin{aligned}
 p(a)&=\frac{H_1(a)}{a+H_1(a)},\\
 \Delta_\beta(p(a))&=p(a)(1+a^2)+(1-p(a))H_2(a).
\end{aligned}
\else
 p(a)=\frac{H_1(a)}{a+H_1(a)},\quad
 \Delta_\beta(p(a))=p(a)(1+a^2)+(1-p(a))H_2(a).
\fi
\]
Both $p(a)$ and $\Delta_\beta(p(a))$ decrease from one to zero. Tail integration gives
\[
\ifCLASSOPTIONtwocolumn
\begin{aligned}
 H_1(a)&=\int_a^\infty\mathbb{P}(|Z|>x)\,\mathrm{d}x,\\
 H_2(a)&=2\int_a^\infty(x-a)\mathbb{P}(|Z|>x)\,\mathrm{d}x.
\end{aligned}
\else
 H_1(a)=\int_a^\infty\mathbb{P}(|Z|>x)\,\mathrm{d}x,\quad
 H_2(a)=2\int_a^\infty(x-a)\mathbb{P}(|Z|>x)\,\mathrm{d}x.
\fi
\]
For $x\ge0$, $\mathbb{P}(|Z|>x)$ equals $\operatorname{erfc}(x/\sqrt2)$ for $\beta=1$ and $e^{-x^2}$ for $\beta=2$. Here $\operatorname{erfc}(u)=(2/\sqrt{\pi})\int_u^\infty e^{-t^2}\,\mathrm{d}t$ denotes the complementary error function. Integration by parts gives
\begin{align*}
 \beta=1:\quad H_1(a)&=\sqrt{2/\pi}\,e^{-a^2/2}-a\operatorname{erfc}(a/\sqrt2),\\
 H_2(a)&=\operatorname{erfc}(a/\sqrt2)-aH_1(a),\\[3pt]
 \beta=2:\quad H_1(a)&=\tfrac{\sqrt\pi}{2}\operatorname{erfc}(a),\\
 H_2(a)&=e^{-a^2}-2aH_1(a).
\end{align*}
For each $d$ in Table~\ref{tab:threshold}, we solve $\Delta_\beta(p(a))=d$ by bisection. The corresponding ratios are $p_\beta(d)=p(a)$ and $p_\beta(d)/d$, each rounded to six decimal places. Direct integration against the density of $|Z|$ checks both the first-order condition and the threshold equation.

\section{Additional Matrix Constructions and Proofs}\label{app:examples}
\subsection{Real Fourier Measurements in Every Dimension}\label{app:realorder}
Group the cyclic DFT frequencies into blocks $B=\{\xi,-\xi\}$, each a singleton or a conjugate pair. Start with $R=\varnothing$. At each step, add to $R$ a remaining block minimizing
\[
 \sum_{x\ne0}|S_R(x)|^2\operatorname{Re}\big(\overline{S_R(x)}S_B(x)\big).
\]
The scores sum to $-\sum_{x\ne0}|S_R(x)|^4$, so the minimum is nonpositive. Since $|S_B|\le2$, expanding $|S_R+S_B|^4$ bounds the increase in $\sum_{x\ne0}|S_R(x)|^4$ by $C\sum_{x\ne0}(|S_R(x)|^2+1)$. By Parseval, the increase is $O(N^2)$ per step, hence $O(N^3)$ in total. Thus~\eqref{eq:energy} gives~\eqref{eq:criterion}. Replacing each conjugate pair by $\sqrt2$ times the real and imaginary parts of one normalized row preserves the projection. A prefix that splits a pair adds one row $\bm v^*$ with $\|\bm v\|_\infty\le\sqrt{2/N}$. Since $L_4(\bm v\bm v^*-\bm I_N/N)=O(N^{-3/4})$, such prefixes also satisfy~\eqref{eq:criterion}.

\subsection{Further Unions of Bases}\label{app:bases}
For fixed $L\ge2$, we verify the bound $\|\bm U_a^*\bm U_b\|_{\max}\le B/\sqrt n$ of Section~\ref{sec:frames} for distinct bases in two constructions.
\subsubsection{Modulated Fourier bases}
Let $\omega=\exp(2\pi\mathrm i/n)$ and set $\bm D_a=\operatorname{diag}(\omega^{at^2})_{t=0}^{n-1}$ for $a=0,\ldots,L-2$. Consider
\[
 [\,\bm I_n\ \bm D_0\bm F_n\ \cdots\ \bm D_{L-2}\bm F_n\,].
\]
For distinct modulations, the cross inner products have the form $S/n$, where $S=\sum_{t\bmod n}\omega^{ct^2+jt}$ and the sum runs over $t=0,\ldots,n-1$. Here $c$ is the difference of the modulation indices, $1\le|c|\le L-2$, and $j$ is the difference of the column indices. Grouping the terms of $|S|^2$ by the difference $u$ of the indices gives
\[
\ifCLASSOPTIONtwocolumn
\begin{aligned}
 |S|^2&=\sum_{u\bmod n}\omega^{cu^2+ju}\sum_{t\bmod n}\omega^{2cut}\\
 &\le n\gcd(2|c|,n)\le 2|c|n.
\end{aligned}
\else
 |S|^2=\sum_{u\bmod n}\omega^{cu^2+ju}\sum_{t\bmod n}\omega^{2cut}
 \le n\gcd(2|c|,n)\le 2|c|n.
\fi
\]
Here $\gcd$ denotes the greatest common divisor. The inner sum is $n$ if $n$ divides $2cu$ and zero otherwise. Exactly $\gcd(2|c|,n)$ residues $u$ satisfy this divisibility condition. Thus $B=\max(1,\sqrt{2(L-2)})$ suffices, even for composite $n$.

\subsubsection{Real mutually unbiased bases}
For $q=2^m$, let $\mathbb F_q$ be the field of order $q$ with binary subfield $\mathbb F_2$. Take $n=q^2$, choose a nonzero $\mathbb F_2$-linear map $\lambda:\mathbb F_q\to\mathbb F_2$, and set $\chi(u)=(-1)^{\lambda(u)}$. Index rows and columns by pairs in $\mathbb F_q^2$ and put
\[
 W_a((x,y),(v,w))=q^{-1}\chi(axy+vx+wy),\quad a\in\mathbb F_q .
\]
Since $\sum_y\chi(uy)=q\mathbf{1}_{\{u=0\}}$, the columns of $\bm W_a$ are orthonormal. For $a\ne b$, summing over $y$ in a cross inner product leaves just the unique $x$ satisfying $(b-a)x+w'-w=0$. The modulus is $1/q$. Once $q\ge L-1$, we may concatenate $\bm I_n$ and any $L-1$ of these matrices with $B=1$.

\subsection{Haar Subspaces and Random Bases}\label{app:haar}
A Haar orthogonal or unitary matrix is uniformly distributed on its group.
\begin{proposition}[Haar row spaces and bases]\phantomsection\label{pr:haar}
The $\ell_4$ norm bound~\eqref{eq:criterion} holds with high probability for a Haar row space of dimension $M$ and for a union of a fixed number $L\ge2$ of independent Haar bases.
\end{proposition}
\begin{IEEEproof}
For a vector $\bm g$ of $n$ independent standard Gaussians, $\mathbb{E}\|\bm g\|_4\le C n^{1/4}$. The $\ell_4$ norm is 1-Lipschitz, and $\|\bm g\|_2\ge\sqrt{n/2}$ except with exponentially small probability. Thus, Gaussian concentration~\cite{boucheron} gives
\[
 \mathbb{P}\{\|\bm g/\|\bm g\|_2\|_4>C n^{-1/4}\}\le C\exp(-c\sqrt n).
\]
By a union bound, every row and column of a Haar orthogonal or unitary matrix has $\ell_4$ norm at most $Cn^{-1/4}$ with high probability. The change of basis between independent Haar bases is itself Haar. Hence the bound in Section~\ref{sec:frames} applies to any fixed number of independent Haar bases.

For a Haar projection of rank $M$, $H_{jj}=\|\bm H\bm e_j\|_2^2$ is distributed as the fraction of a standard Gaussian vector's energy in its first $M$ coordinates~\cite{haar}. The chi-square bound~\eqref{eq:chi} in Appendix~\ref{app:se} and a union bound imply
\[
 \max_j|H_{jj}-d_N|=O(\sqrt{\log N/N})
\]
with high probability. There is a separate, simple argument for the remaining entries of column $j$. Their squared moduli sum to $H_{jj}-H_{jj}^2$ by idempotence. Conditional on $H_{jj}$, their joint law is invariant under every rotation fixing $\bm e_j$, so the off-diagonal part is uniform on the sphere of radius $\sqrt{H_{jj}(1-H_{jj})}$. The sphere estimate above, followed by a union bound over the columns, gives~\eqref{eq:criterion}.
\end{IEEEproof}

Right invariance gives the Haar row-space distribution for standard Gaussian matrices and for fixed sets of rows of Haar matrices. Both therefore have the Gaussian BP threshold.

\subsection{Independent Masks on Fixed Bases}\label{app:masks}
\begin{proposition}[Independently masked bases]\phantomsection\label{pr:masks}
Fix $L\ge2$ and let $\bm U_0,\ldots,\bm U_{L-1}$ be orthogonal or unitary matrices of order $n$ with entries bounded by $B/\sqrt n$ for a fixed $B$. Multiply the rows of each block by independent uniform signs or phases, independently across blocks. The resulting union satisfies~\eqref{eq:criterion} with high probability.
\end{proposition}
\begin{IEEEproof}
For $a\ne b$, column $j$ of the change of basis has the law of
\[
 \bm U_a^*\operatorname{diag}((\bm U_b)_{:j})\bm\epsilon ,
\]
where the entries of $\bm\epsilon$ are independent uniform signs or phases. Each output coordinate has fourth moment $O(n^{-2})$ by independence and centering, since the squared coefficients sum to at most $B^2/n$. Therefore, the expected $\ell_4$ norm is $O(n^{-1/4})$. As a function of $\bm\epsilon$, this norm is convex and $B/\sqrt n$-Lipschitz. The concentration inequality~\eqref{eq:tal} bounds the probability of a deviation $n^{-1/4}$ by $C\exp(-c\sqrt n)$. A union bound over the columns and pairs proves~\eqref{eq:criterion} for the union.
\end{IEEEproof}

Thus, independent row masks give the Gaussian BP threshold even when all the original bases are identical.

\subsection{Random Mixing}\label{app:mix}
The following construction mixes the columns of a prescribed matrix by a random diagonal mask and a bounded transform.

\begin{proposition}[Random mixing]\phantomsection\label{pr:mix}
Let $\bm B$ be any fixed full-row-rank $M\times N$ matrix, $\bm P$ its row-space projection, and $\bm U$ orthogonal or unitary with $\|\bm U\|_{\max}\le C/\sqrt N$. Let $\bm\Lambda$ be diagonal with independent uniform signs or phases and let $\bm\Pi$ be an independent uniform permutation matrix. Write $\bm P_{\rm diag}$ for the diagonal part of $\bm P$. Then $\bm B\bm\Pi\bm\Lambda\bm U$ satisfies~\eqref{eq:criterion} with high probability. One may omit $\bm\Pi$ if
\[
 L_4\big(\bm U^*(\bm P_{\rm diag}-d_N\bm I_N)\bm U\big)^4=O(1/N),
\]
in particular if all diagonal entries of $\bm P$ are equal.
\end{proposition}
\begin{IEEEproof}
Fix the permutation and absorb it into $\bm B$. Write $\bm K=\bm P-\bm P_{\rm diag}$, so $\|\bm K\|_{\mathrm{op}}\le2$. Each term of $\bm U^*\bm\Lambda^*\bm K\bm\Lambda\bm U$ involves phases at distinct indices because $K_{ii}=0$. We separate these indices by a random partition.

For a column $\bm u$ of $\bm U$, include each index in $S$ independently with probability $1/2$ and let $\bm P_S$ project onto those coordinates. Each ordered pair of distinct indices crosses this cut in the specified direction with probability $1/4$. Thus
\[
 \bm U^*\bm\Lambda^*\bm K\bm\Lambda\bm u=4\mathbb{E}_S\bm Z_S,
\]
where $\bm Z_S=\bm U^*\bm\Lambda^*\bm y$ and $\bm y=\bm P_S\bm K\bm P_{S^c}\bm\Lambda\bm u$. Thus $\bm y$ uses only phases on $S^c$.
For a fixed cut, $\|\bm y\|_2\le2$. Each entry is a sum of independent centered terms with squared coefficient sum at most $C/N$. Applying the bounded-sum inequality to both real components gives $\|\bm y\|_\infty\le N^{-3/8}$ except with probability $CN\exp(-cN^{1/4})$. Given $\bm y$, the phases on $S$ are still independent and uniform. Coordinate $k$ of $\bm Z_S$ has conditional fourth moment at most $C(\sum_i|U_{ik}|^2|y_i|^2)^2\le C/N^2$. Also $\|\bm Z_S\|_4$ is convex and $\|\bm y\|_\infty$-Lipschitz in these remaining phases. By~\eqref{eq:tal}, uniformly in $S$,
\[
 \mathbb{P}_{\bm\Lambda}\{\|\bm Z_S\|_4>C' N^{-1/4}\}\le CN\exp(-cN^{1/4}) .
\]
A union bound over $2^N$ cuts would overwhelm the tail bound for a fixed cut. However, the column depends only on the average over cuts. Let $b(\bm\Lambda)$ be the fraction of cuts on which the bound fails. Fubini's theorem gives $\mathbb{E}_{\bm\Lambda}b(\bm\Lambda)\le CN\exp(-cN^{1/4})$. By Markov's inequality, the fraction is at most $N^{-1/4}$ except with probability $CN^{5/4}\exp(-cN^{1/4})$. Since $\|\bm Z_S\|_4\le2$ always, on this event of high probability
\[
 \|4\mathbb{E}_S\bm Z_S\|_4\le 4C'N^{-1/4}+8b(\bm\Lambda)=O(N^{-1/4}).
\]
A union bound over the $N$ columns completes the off-diagonal estimate.

Without a permutation, the centered diagonal contribution is controlled by hypothesis. With a random permutation, sort the original diagonal as $1\ge\theta_0\ge\cdots\ge\theta_{N-1}\ge0$. Let $R_l$ be the positions of $\theta_0,\ldots,\theta_{l-1}$ after permutation, with indicator vector $\mathbf 1_{R_l}$. The permuted diagonal minus its mean is
\[
 \sum_{l=1}^{N-1}(\theta_{l-1}-\theta_l)(\mathbf{1}_{R_l}-(l/N)\bm 1).
\]
The coefficients are nonnegative with sum at most one. Each $R_l$ is a uniform $l$-set. The probability estimate in the proof of Proposition~\ref{pr:rows} permits a union bound over all $l$. Conjugate the corresponding diagonal matrices by $\bm U$ and use the triangle inequality column by column.
\end{IEEEproof}

For random unitary convolution, the Gaussian BP threshold holds even at fixed output positions. For example, take $\bm B=\bm R_\Omega\bm F_N^*$, where $\bm R_\Omega$ restricts the output to a fixed set $\Omega$ of $M$ positions. Since $\bm P$ has constant diagonal, $\bm R_\Omega\bm F_N^*\bm\Lambda\bm F_N$ satisfies~\eqref{eq:criterion} without a permutation, even for consecutive outputs. In contrast, the phases in $\bm R_\Omega\bm F_N\bm\Lambda$ leave $L_4(\bm T)$ unchanged. Walsh matrices with random spectral signs give a real counterpart.

\section{Independent Entries}\label{app:iid}
\begin{proposition}[Independent entries]\phantomsection\label{pr:iid}
Let $\bm A$ have independent real or complex entries $X_{ij}$ with $\mathbb{E} X_{ij}=0$ and $\mathbb{E}|X_{ij}|^2=1$. If the family $\{|X_{ij}|^8\}_{N,i,j}$ is uniformly integrable, then $\bm A$ has full row rank and satisfies~\eqref{eq:criterion} with high probability.
\end{proposition}
\begin{IEEEproof}
We use the uniform integrability assumption in the form
\[
 \lim_{L\to\infty}\sup_{N,i,j}\mathbb{E}\big[|X_{ij}|^8\mathbf{1}_{\{|X_{ij}|>L\}}\big]=0.
\]
We analyze column $j$ of the projection by first removing column $j$ of $\bm A$.

\subsection{Two Estimates for a Single Column}
We write $\bm a=\bm A_{:j}$, let $\bm A_{-j}$ denote the matrix with column $j$ deleted, and set
\[
 \bm S_j=\bm A_{-j}\bm A_{-j}^*,\quad
 \bm B_j=\bm A_{-j}^*\bm S_j^{-1},\quad
 \lambda_j=\bm a^*\bm S_j^{-1}\bm a .
\]
With $\lambda_{\min}$ denoting the smallest eigenvalue, assume for now that
\begin{equation}\label{eq:del}
 \min_j\lambda_{\min}(\bm S_j)\ge c N .
\end{equation}
The eigenvalue bound~\eqref{eq:del}, proved in the next subsection, ensures full row rank after any one column deletion. Applying $\bm A\bm A^*=\bm S_j+\bm a\bm a^*$ to $\bm S_j^{-1}\bm a$ gives $(1+\lambda_j)\bm a$, so
\[
 (\bm A\bm A^*)^{-1}\bm a=\frac{\bm S_j^{-1}\bm a}{1+\lambda_j}.
\]
Taking inner products with the columns of $\bm A$ gives
\begin{equation}\label{eq:leaveone}
 \bm H_{-j,j}=\frac{\bm B_j\bm a}{1+\lambda_j},\quad
 H_{jj}=\frac{\lambda_j}{1+\lambda_j}.
\end{equation}
The notation $-j$ on the left omits entry $j$. Write $\bm S_j^{-1/2}$ for the positive definite square root of $\bm S_j^{-1}$. Since $\bm B_j^*\bm B_j=\bm S_j^{-1}$,
\begin{equation}\label{eq:deletionop}
 \|\bm B_j\|_{\mathrm{op}}=\|\bm S_j^{-1/2}\|_{\mathrm{op}}\le C N^{-1/2}.
\end{equation}
Thus we need to control $\|\bm B_j\bm a\|_4$ off the diagonal and $\lambda_j=\|\bm S_j^{-1/2}\bm a\|_2^2$ on it.

\subsubsection{Using the trace to locate the diagonal entries}
Conditional on $\bm A_{-j}$, the mean of the quadratic form $\lambda_j$ is $\operatorname{tr}\bm S_j^{-1}$. These means depend on $j$, but the rank-one inverse identity gives
\[
 (\bm A\bm A^*)^{-1}=\bm S_j^{-1}
 -\frac{\bm S_j^{-1}\bm a\bm a^*\bm S_j^{-1}}{1+\lambda_j}.
\]
Taking traces and using $\bm a^*\bm S_j^{-2}\bm a\le
\|\bm S_j^{-1}\|_{\mathrm{op}}\lambda_j$ yields
\[
 0\le\operatorname{tr}\bm S_j^{-1}-\operatorname{tr}(\bm A\bm A^*)^{-1}
 =\frac{\bm a^*\bm S_j^{-2}\bm a}{1+\lambda_j}\le C/N .
\]
Suppose $|\lambda_j-\operatorname{tr}\bm S_j^{-1}|\le u$ for every $j$. Then, all $\lambda_j$ are within $u+C/N$ of the same number. The map $x\mapsto x/(1+x)$ is 1-Lipschitz on $[0,\infty)$, so the same is true of the $H_{jj}$ about another common number. But their exact average is $\operatorname{tr}\bm H/N=d_N$. Hence
\begin{equation}\label{eq:avgdiag}
 \max_j|H_{jj}-d_N|\le2u+C/N .
\end{equation}
Thus concentration around the conditional means gives concentration around $d_N$.

\subsection{A Lower Bound After Every Deletion}
To control $\bm S_j^{-1}$ uniformly in $j$, we prove~\eqref{eq:del} by bounding the smallest singular value of $\bm A_{-j}^*$ from below. For independent real entries with a common fixed law, this bound follows from~\cite{tikh}. Our argument also allows dependence between the real and imaginary parts of an entry.
We divide the columns of $\bm A_{-j}^*$ into small groups and project away the other groups when testing each one. This lets us use a finite net on a low-dimensional sphere while retaining a subspace of dimension proportional to $N$.

\subsubsection{Retaining a subspace of proportional dimension}
Fix $j$ and choose $\gamma>0$ so that $N-1-M\ge3\gamma N$ eventually. We divide the $M$ columns of $\bm A_{-j}^*$ into $g$ groups, each of size at most $\eta N$, where $\eta>0$ will be fixed below and $g$ is bounded in terms of $\eta$. Consider one group $\bm B$ of size $(N-1)\times h$.

The uniform eighth-moment bound implies uniform integrability of the squared moduli. Thus we may choose a fixed $L$ so large that, for every entry $X$,
\[
 \mathbb{P}(|X|>L)<\gamma/2,\quad
 \tfrac12\le\operatorname{Var}(X\mid |X|\le L)\le2 .
\]
Here variance means the second absolute moment about the mean. Indeed, $\mathbb{E}|X|^2\mathbf{1}_{\{|X|>L\}}$ tends uniformly to zero, as does $|\mathbb{E} X\mathbf{1}_{\{|X|>L\}}|$, and the conditioning probability tends uniformly to one.

Reveal all other groups, the positions in $\bm B$ where the modulus exceeds $L$, and the values at those positions. Denote this information by $\mathcal F$. A bounded-sum tail bound for the independent indicators and a union bound over the columns show that, except with probability $CN\exp(-cN)$, at most $\gamma N$ entries per column of $\bm B$ have been revealed. Work with such a realization.

Let $\bm P$ project onto the orthogonal complement of the span of the other groups and the columns of $\mathbb{E}[\bm B\,|\,\mathcal F]$. This projection is known given $\mathcal F$, and
\[
 \operatorname{rank}(\bm P)\ge N-1-(M-h)-h\ge3\gamma N .
\]
Subtracting the conditional mean $\mathbb{E}[\bm B\,|\,\mathcal F]$ from $\bm B$ leaves $\bm P\bm B$ unchanged and sets the revealed entries to zero. Given $\mathcal F$, the remaining entries are independent, have mean zero and variances $\sigma_{il}^2\in[1/2,2]$, and are bounded in modulus by $2L$.

\subsubsection{From one fixed input to a whole group}
For a unit vector $\bm v\in\mathbb{F}^h$, let $Y_{\bm v}=\|\bm P\bm B\bm v\|_2$. Write $U_l$ for the unrevealed positions in column $l$. Independence removes the cross terms in the squared norm, giving
\[
 \mathbb{E}[Y_{\bm v}^2\,|\,\mathcal F]
 =\sum_{l=0}^{h-1}|v_l|^2\sum_{i\in U_l}\sigma_{il}^2P_{ii}.
\]
Since $0\le P_{ii}\le1$, deleting at most $\gamma N$ positions removes at most $\gamma N$ from the trace in each inner sum. Before weighting by the variances, at least $2\gamma N$ remains. Thus
\[
 \gamma N\le\mathbb{E}[Y_{\bm v}^2\,|\,\mathcal F]\le2N .
\]
As a function of the unrevealed entries, $Y_{\bm v}$ is convex. It is also 1-Lipschitz in the Frobenius norm because a perturbation $\bm E$ changes it by at most $\|\bm P\bm E\bm v\|_2\le\|\bm E\|_{\rm F}$. Inequality~\eqref{eq:tal} bounds its conditional variance by $CL^2$. Subtracting the conditional variance from the conditional second moment gives a lower bound of $\gamma N-CL^2$ for the square of the conditional mean. Applying~\eqref{eq:tal} again at a deviation proportional to $\sqrt N$, we obtain fixed constants $c_1,C_1,c_2>0$ such that
\[
 \mathbb{P}\{Y_{\bm v}\notin[c_1\sqrt N,C_1\sqrt N]\mid\mathcal F\}
 \le C\exp(-c_2 N).
\]

An $\epsilon$-net is a subset of the unit sphere such that every unit vector is within Euclidean distance $\epsilon$ of a net point. Packing disjoint balls of radius $\epsilon/2$ gives a net in $\mathbb F^h$ of size at most $(1+2/\epsilon)^{2h}$. Choose $\epsilon$ first, so that $\epsilon C_1/(1-\epsilon)<c_1/2$. Then choose $\eta$ so small that $2\eta\log(1+2/\epsilon)<c_2/2$. A union bound gives both inequalities on the net with exponentially high conditional probability. Approximating a unit vector by a net point gives in turn
\[
\ifCLASSOPTIONtwocolumn
\begin{aligned}
 \|\bm P\bm B\|_{\mathrm{op}}&\le C_1\sqrt N+\epsilon\|\bm P\bm B\|_{\mathrm{op}},\\
 \inf_{\|\bm v\|_2=1}Y_{\bm v}&\ge c_1\sqrt N-\epsilon\|\bm P\bm B\|_{\mathrm{op}}.
\end{aligned}
\else
 \|\bm P\bm B\|_{\mathrm{op}}\le C_1\sqrt N+\epsilon\|\bm P\bm B\|_{\mathrm{op}},
 \quad
 \inf_{\|\bm v\|_2=1}Y_{\bm v}
 \ge c_1\sqrt N-\epsilon\|\bm P\bm B\|_{\mathrm{op}}.
\fi
\]
Since $\|\bm P\bm B\|_{\mathrm{op}}\le C_1\sqrt N/(1-\epsilon)$, we obtain $\inf_{\|\bm v\|_2=1}Y_{\bm v}\ge c_1\sqrt N/2$.

\subsubsection{Putting the groups back together}
We average over the revealed data and take a union bound over groups and deletions. Given any unit vector $\bm x\in\mathbb{F}^M$, some group of its coordinates has norm at least $1/\sqrt g$. Apply the projection for that group. It kills every other group, and the bound just proved gives
\[
 \|\bm A_{-j}^*\bm x\|_2\ge\|\bm P\bm A_{-j}^*\bm x\|_2
 \ge c_1\sqrt{N}/(2\sqrt g).
\]
Squaring proves~\eqref{eq:del} uniformly in $j$.

\subsection{Estimates for a Truncated Column}
Fix $j$ and condition only on $\bm A_{-j}$ with $\lambda_{\min}(\bm S_j)\ge cN$. Under this conditioning, column $\bm a$ still has independent entries. We impose the simultaneous event~\eqref{eq:del} only after bounding the exceptional probability for each $j$.

Choose $3/16<\alpha<1/4$ and put $L=N^\alpha$. We truncate and center each entry of $\bm a$:
\[
 \widetilde a_l=a_l\mathbf{1}_{\{|a_l|\le L\}}-\mathbb{E}[a_l\mathbf{1}_{\{|a_l|\le L\}}].
\]
The uniform eighth-moment bound gives $\mathbb{E}[|a_l|^b\mathbf{1}_{\{|a_l|>L\}}]\le C L^{b-8}$ for $b=1,2$. Thus the centering correction is $O(L^{-7})$, the variance differs from one by $O(L^{-6})$, and the fourth moments remain bounded. We consider
\[
 g_1=\|\bm B_j\widetilde{\bm a}\|_4,\quad
 g_2=\|\bm S_j^{-1/2}\widetilde{\bm a}\|_2.
\]
Both functions are convex and $C N^{-1/2}$-Lipschitz by~\eqref{eq:deletionop}. Since $|\widetilde a_l|\le2L$,~\eqref{eq:tal} gives the conditional bound
\begin{equation}\label{eq:inputtail}
 \mathbb{P}\{\max_{i=1,2}|g_i-\mathbb{E} g_i|>t\}
 \le C\exp(-cNt^2/L^2).
\end{equation}
At $t=N^{-1/4}$, the exponent is of order $N^{1/2-2\alpha}$. The upper bound on $\alpha$ makes the probability summable over the $N$ columns.

\subsubsection{Off-diagonal entries}
For a row $\bm v^*$ of $\bm B_j$, independence and centering eliminate every term with an unpaired index in the fourth moment. The remaining terms have either one index repeated four times or two pairs. Since the fourth moments are uniformly bounded,
\[
 \mathbb{E}|\bm v^*\widetilde{\bm a}|^4
 \le C\Big(\sum_l |v_l|^4+\sum_{l\ne m}|v_l|^2|v_m|^2\Big)
 \le C\|\bm v\|_2^4\le C/N^2 .
\]
Summing over the rows gives $\mathbb{E} g_1^4\le C/N$. Hence $\mathbb{E} g_1\le C N^{-1/4}$, and~\eqref{eq:inputtail} gives $g_1\le C N^{-1/4}$ outside the stated exceptional event.

\subsubsection{Diagonal entries}
The covariance of the truncated column is diagonal. Since $\operatorname{tr}\bm S_j^{-1}\le C$, we obtain
\[
 |\mathbb{E} g_2^2-\operatorname{tr}\bm S_j^{-1}|\le C L^{-6}\operatorname{tr}\bm S_j^{-1}\le C L^{-6}.
\]
In particular, $\mathbb{E} g_2\le C$. Integrating~\eqref{eq:inputtail} gives $\operatorname{Var} g_2\le C L^2/N$. On $|g_2-\mathbb{E} g_2|\le N^{-1/4}$, we have
\[
\ifCLASSOPTIONtwocolumn
\begin{aligned}
 &|g_2^2-\operatorname{tr}\bm S_j^{-1}|\\
 &\quad\le N^{-1/4}(2\mathbb{E} g_2+N^{-1/4})+\operatorname{Var} g_2+C L^{-6}\\
 &\quad\le C N^{-1/4}.
\end{aligned}
\else
 |g_2^2-\operatorname{tr}\bm S_j^{-1}|
 \le N^{-1/4}(2\mathbb{E} g_2+N^{-1/4})+\operatorname{Var} g_2+C L^{-6}
 \le C N^{-1/4}.
\fi
\]
The bounds are uniform in the conditioned matrix. A union bound, followed by~\eqref{eq:del}, makes them simultaneous with high probability.

\subsection{Restoring the Discarded Entries}
We now bound the size and number of the discarded entries.
\begin{enumerate}
\item Uniform integrability gives $\sup_{N,i,j}x^8\mathbb{P}(|X_{ij}|>x)\to0$ as $x\to\infty$. With $x=N^{1/4}$, the probability that any of the $MN$ entries exceeds $x$ in modulus is $N^2o(N^{-2})=o(1)$.
\item There are at most $N^3$ pairs of entries in the same column. By independence and the eighth-moment bound, the probability that both entries of any such pair exceed $L$ in modulus is at most $CN^3L^{-16}=o(1)$ since $\alpha>3/16$.
\end{enumerate}
With high probability, in each column the vector of discarded entries has at most one nonzero coordinate, of modulus at most $N^{1/4}$. By~\eqref{eq:deletionop}, restoring this vector and the means changes either output norm by at most
\[
 C N^{-1/2}N^{1/4}+C L^{-7}=O(N^{-1/4}).
\]
In particular, the restored Euclidean norm $\|\bm S_j^{-1/2}\bm a\|_2$ remains bounded, so squaring it also costs at most $O(N^{-1/4})$. On the intersection of these high-probability events, we have
\[
 \max_j\|\bm B_j\bm A_{:j}\|_4\le C N^{-1/4},\quad
 \max_j|\lambda_j-\operatorname{tr}\bm S_j^{-1}|\le C N^{-1/4}.
\]
Since $1+\lambda_j\ge1$, equations~\eqref{eq:leaveone} and~\eqref{eq:avgdiag} yield
\[
 \max_j\left(\|\bm H_{-j,j}\|_4^4+|H_{jj}-d_N|^4\right)\le C/N .
\]
The left side equals $L_4(\bm T)^4$, proving~\eqref{eq:criterion}.
\end{IEEEproof}

For a common entry distribution, the moment condition reduces to a finite eighth moment, so the Gaussian BP threshold applies to both Rademacher and uniform-phase matrices.

\section*{Acknowledgment}
The authors independently formulated the $\ell_4$-norm criterion for the centered row-space projection, drawing on their proofs of the BP phase transition for randomly subsampled unitary matrices and the identity--Fourier pair $[\bm I_n\ \bm F_n]$. AI tools played no role in formulating this criterion. The authors independently developed the proof of Lemma~\ref{le:match} in Appendix~\ref{app:se}, a central technical challenge of this work. The proof builds on the iterative projection approximation idea introduced in their earlier work~\cite[Lemma~1]{chen}, extending it from projections onto independently sampled batches of rows to repeated applications of a single fixed projection. AI tools were used to explore mathematical arguments, check and rewrite proofs, and improve the language of the manuscript. The authors wrote the original draft, verified all proofs, reviewed the entire manuscript, and take full responsibility for all content.

\bibliographystyle{IEEEtran}
\bibliography{references}
\end{document}